\providecommand{\runningpagewiselinenumbers}{}
\providecommand{\linenumbers}{}

\documentclass[desactivate]{aa}

\usepackage{graphicx}
\usepackage[dvipsnames]{xcolor}
\usepackage[T1]{fontenc}
\usepackage{txfonts}
\usepackage{xfrac}
\usepackage[colorlinks=true,linkcolor=blue,citecolor=blue,urlcolor=blue]{hyperref}
\usepackage{amsmath}
\usepackage{amssymb}	
\usepackage[flushleft]{threeparttable}
\usepackage{rotating}
\usepackage{enumitem}
\usepackage{enumerate}
\usepackage{xspace}
\usepackage{booktabs} 
\setlist{leftmargin=0.4cm}
\newcommand{\orcid}[1]{\href{https://orcid.org/#1}{\includegraphics[width=10pt]{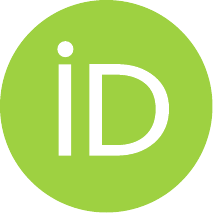}}}

\begin{document} 
   \title{BUDDI-GC: Simultaneous Spectral Decomposition of Galaxy Components and Globular Clusters in Integral-Field Spectroscopy
   }\titlerunning{BUDDI-GC: Galaxy and GC Spectral Extraction
   } 
   \author{Yasna~Ordenes-Brice\~no
          \inst{1}\orcid{0000-0001-7966-7606}
          \and
          Evelyn~J.~Johnston\inst{1}\orcid{0000-0002-2368-6469}
          \and
          Boris~Haeussler\inst{2}
          \and
          Matias~Bla\~na\inst{3}\orcid{0000-0003-2139-0944}
          \and
          Arianna Cortesi\inst{4,5}\orcid{0000-0002-0620-136X}
          \and
          A.~Fraser-McKelvie\inst{6}\orcid{0000-0001-9557-5648}
          \and
          Bruno Rodr\'iguez Del Pino\inst{7}\orcid{0000-0001-5171-3930}
          \and
          Ana L.~Chies-Santos\inst{8}\orcid{0000-0003-3220-0165}
          \and
          Yara L.~Jaff\'e\inst{9,10}\orcid{0000-0003-2150-1130}
          \and
          Sorya~Lambert\inst{1}\orcid{0009-0003-9064-1089}
          \and
          Yun-Kyeong Sheen\inst{11}\orcid{0000-0002-3211-9431}
          \and
          Nair Aparna\inst{12}\orcid{0009-0000-5681-3009}
          }\authorrunning{Y. Ordenes-Briceño et al.}
          
          \institute{Instituto de Estudios Astrof\'isicos, Facultad de Ingenier\'ia y Ciencias, Universidad Diego Portales, Av. Ej\'ercito Libertador 441, Santiago, Chile.\\
              \email{yasna.ordenesbriceno@gmail.com}
          \and 
          European Southern Observatory, Alonso de Cordova 3107, Casilla 19001, Santiago, Chile.
          \and
          Centro Espacial Nacional, Fuerza A\'erea de Chile, Av. Pedro Aguirre Cerda 5500, Cerrillos, Santiago, Chile.
          \and
          Universidade Federal do Rio de Janeiro, Observat\'orio do Valongo, Ladeira do Pedro Ant\^onio, 43, Sa\'ude CEP 20080-090 Rio de Janeiro, RJ, Brazil
          \and
          Instituto de F\'isica, Universidade Federal do Rio de Janeiro, 21941-972 Rio de Janeiro, RJ, Brazil.
          \and
          European Southern Observatory, Karl-Schwarzschild-Stra{\ss}e 2, Garching, 85748, Germany.
          \and
          Centro de Astrobiolog\'ia (CAB), CSIC–INTA, Cra. de Ajalvir Km. 4, 28850 – Torrej\'on de Ardoz, Madrid, Spain.
          \and
          Instituto de F\'isica, Universidade Federal do Rio Grande do Sul (UFRGS), Av. Bento Gon\c{c}alves, 9500, Porto Alegre, RS 91501-970, Brazil.
          \and
          Departamento de F\'isica, Universidad T\'ecnica Federico Santa Mar\'ia, Avenida Espa\~na 1680, Valpara\'iso, Chile.
          \and
          Millennium Nucleus for Galaxies (MINGAL), Chile.
          \and
          Korea Astronomy and Space Science Institute, 776, Daedeokdae-ro, Yuseong-gu, Daejeon 34055, Korea.
          \and
          Instituto de Astronom\'ia y Ciencias Planetarias, Universidad de Atacama, Avenida Copayapu 485, 1530000 Copiap\'o, Chile.
          }

   \date{Received \today; Submitted to A\&A}

 
\abstract
{Globular clusters (GCs) are valuable tracers of galaxy assembly and evolution. Integral-field spectroscopy provides an opportunity to investigate galaxy structure and GC systems within the same observations. However, extracting reliable spectra of compact sources projected against the bright and spatially varying galaxy background remains challenging, particularly in high surface brightness regions.}
{We present an extension of the Bulge and Disc Decomposition of IFU Data (\texttt{BUDDI}) software, designed to simultaneously model galaxy structural components and embedded point-like sources in integral-field datacubes, enabling the extraction of individual spectra for their spectroscopic analysis.}
{The new implementation, \texttt{BUDDI}-GC, incorporates point spread function components into the standard \texttt{BUDDI} workflow. Candidate sources are identified through image processing and source extraction on MUSE datacubes, and fitted simultaneously with the galaxy using \texttt{GALFITM}. Individual datacubes and spectra are obtained for each model component, with radial velocities measured through full-spectrum fitting with \texttt{pPXF}. We demonstrate the method using MUSE observations of the lenticular galaxy CCC\,122 (NGC\,4706), a member of the Centaurus Cluster.}
{The decomposition recovers the bulge, disc, and lens components of CCC\,122, with consistent stellar radial velocities ($v_{\rm sys}\simeq3740$--$3775~{\rm km\,s^{-1}}$). We also extract 57 point-like sources within the MUSE field of view, identifying 28 GC candidates, eight foreground stars, and six likely background galaxies; 15 sources remain unclassified due to insufficient spectral quality. The GC candidates exhibit a range of velocity offsets relative to the host galaxy, with some following its stellar rotation. One candidate has a radial velocity of $3013\pm21~{\rm km\,s^{-1}}$, consistent with that of a nearby dwarf companion ($3142\pm34~{\rm km\,s^{-1}}$), suggesting an association with this galaxy rather than CCC\,122. Exploratory stellar population fits for selected candidates indicate predominantly metal-poor, intermediate-to-old populations, although the low continuum S/N ($\sim11$--16) limits these estimates.}
{\texttt{BUDDI}-GC enables the simultaneous spectroscopic analysis of galaxy structural components and embedded compact sources, providing a new approach to investigating GC systems in complex galaxy environments. Its application to larger samples will allow studies of the connection between GC populations, galaxy structure, and galaxy assembly.}

\maketitle
\section{Introduction}
\label{sec:intro}

Globular clusters (GCs) are unique tracers of the assembly history of their host galaxies, preserving information about the physical conditions at the time of their formation \citep{brodie2006,beasley2020}. They are among the oldest stellar systems in the Universe \citep[e.g.][]{vandenberg1996,fahrion2020}, with recent James Web Space Telescope (JWST) observations revealing GC progenitor candidates already in place at very high redshift \citep{vanzella2022,mowla2024}. As such, GCs have survived cosmic evolution from gas-rich, turbulent environments \citep{ma2020}, while being redistributed throughout their host galaxies by merger events \citep{kruijssen2015,li2019}, which also contribute to the growth of GC systems \citep{forbes2011,beasley2018,ramosalmendares2020,alamo2021,moura2025}. The richness of a galaxy's GC system is closely linked to both its mass and environment. In particular, galaxies residing in dense environments, such as galaxy clusters, generally host significantly richer GC systems than galaxies in groups or in isolation. A striking example is the Virgo Cluster, where thousands of GCs have been identified and studied around its member galaxies \citep{peng2006,peng2008}, in contrast to the poorer GC populations typically found in lower-density environments \citep[e.g.][]{barmby2000,taylor2017}.

Because GC systems retain the imprint of their host galaxies' assembly histories, they provide a powerful tool for distinguishing between the evolutionary pathways proposed for lenticular galaxies. Among the different galaxy morphological types, lenticular galaxies (S0s) are particularly intriguing. They exhibit disc-like morphologies but are characterized by redder colors and predominantly old stellar populations \citep[e.g][]{bedregal2011,johnston2022a,johnston2022b}. Their origin has been the subject of long-standing debate, with growing evidence that the dominant evolutionary pathway depends strongly on both galaxy mass and environment 
\citep{frasermcKelvie2018,coccato2022}. Lenticular galaxies in the field and in galaxy groups are thought to form primarily through merger-driven processes \citep{bekki2011,tapia2017}, producing systems that are generally more massive, have lower angular momentum, and host older, more metal-poor stellar populations \citep{coccato2022}. In contrast, S0 galaxies in clusters are widely believed to originate from spiral galaxies that have been transformed by environmental processes, such as ram-pressure stripping and starvation, as they fall into dense environments \citep[e.g.][]{crowl2005,vandenbergh2009,frasermcKelvie2018}. Kinematic information therefore provides a key diagnostic for distinguishing between these evolutionary pathways \citep{coccato2020}. Combining the stellar populations and kinematics of globular clusters with those of the individual structural components of S0 galaxies offers a unique opportunity to reconstruct their assembly histories and test competing formation scenarios.

To exploit the fossil record preserved by GC systems, spectroscopy and multi-wavelength photometry provide highly complementary information \citep[e.g.][]{forbes2018}. Spectroscopy enables the characterization of GCs from the innermost regions of galaxies to their outskirts, providing kinematic confirmation together with stellar population properties derived from their absorption-line spectra \citep{pota2013,usher2015,cortesi2016,fahrion2020,lomeli2024}. 

Complementary wide-field, deep multi-wavelength imaging \citep[e.g.][]{ferrarese2012,munoz2015,venhola2017,ordenesbriceno2018} extends these studies to larger galactocentric radii, enabling the measurement of radial gradients in stellar populations and the spatial distribution of GC systems, while placing them in the context of the surrounding environment in which their host galaxies reside.

To disentangle the assembly history encoded in the integrated light of a galaxy, it is necessary to separate the spectroscopic contribution of its individual structural components. This has become possible with the advent of integral-field unit (IFU) spectrographs that provide wide fields of view and high spatial resolution \citep[e.g.][]{johnston2017,mendes2019,sdesouza2025}. By modelling the galaxy light distribution in each wavelength slice of an IFU datacube, the spectra of the different components can be extracted with minimal contamination from overlapping structures.

Bulge and Disc Decomposition of IFU data \citep[\texttt{BUDDI}][]{johnston2017} is one such approach. The software fits the galaxy light profile simultaneously across the spectral dimension of an IFU datacube, producing wavelength-dependent models for each structural component. Importantly, the decomposition is performed without imposing prior assumptions on the spectral line strengths or stellar populations of the components. The resulting products are individual datacubes and one-dimensional spectra for each fitted structure.

Although \texttt{BUDDI} was originally developed to model bulges and discs \citep[e.g. ][]{johnston2022a,johnston2022b,jegatheesan2024}, it has subsequently been applied to a broader range of galaxy components, including extended stellar haloes \citep{johnston2018}, multiple elliptical components \citep{jegatheesan2025}, lenses in lenticular galaxies \citep{johnston2021}, nuclear star clusters in dwarf galaxies \citep{johnston2020} and the giant spiral Malin~1 \citep{johnston2024}. Furthermore, it has even been used to model and subtract the light of the central galaxy in a cluster to allow a study of the Ly$\alpha$ halo in J122651.3+215220, a strongly-lensed pair of L$^*$ galaxies at $z=2.92$ \citep{solimano2022}.

In this work we present a new extension of \texttt{BUDDI} designed to extract spectra of embedded point-like sources, specifically globular clusters, from IFU datacubes. We refer to this implementation as \texttt{BUDDI}-GC. The method simultaneously models the structural components of the galaxy and the globular cluster candidates, allowing the recovery of both galaxy-component spectra and GC spectra within a single, self-consistent decomposition. As a first test case, we apply \texttt{BUDDI} GC-extended to the lenticular galaxy CCC\,122 (NGC\,4706; Section~\ref{sect:data}). A future study will extend the analysis to a larger sample of S0 galaxies in order to investigate their formation and evolution by combining information from their structural components and globular cluster systems.

This paper is organized as follows. Section~\ref{sect:data} describes the MUSE observations and the \texttt{BUDDI} framework. Section~\ref{sect:method} presents the implementation of \texttt{BUDDI}-GC, the spectral extraction procedure, and the full spectral fitting methodology. The results are presented in Section~\ref{sect:results} and the discussions and summary in the Section~\ref{sect:discussion}.

\section{Data}
\label{sect:data}
The data used in this work are part of the series of articles called "Formation of S0s in extreme environments" \citep{coccato2020,coccato2022,johnston2021}, eight S0 galaxies were observed with the Multi Unit Spectroscopic Explorer \citep[MUSE,][]{bacon2010} located at ESO's VLT-UT4 as part of ESO Programme 096.B-0325 (PI: Jaff\'e), observed in Wide-Field Mode, without adaptive optics. MUSE is an optical integral field spectrograph with Field of view $1\times1\,arcmin^2$, spatial resolution of $0.2\,arcsec/pixel$ and resolving power of $R \simeq1770$ at $4800 \mathring{A}$ and $R \simeq3590$ at $9300 \mathring{A}$. 

\begin{figure}[t]
\centering
\includegraphics[trim=0.1cm 0.1cm 0.1cm 0.1cm,clip,width=\linewidth]{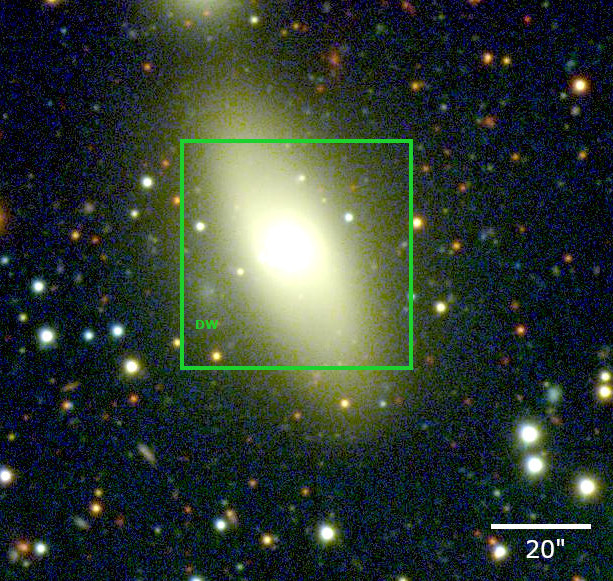}
     \caption{RGB image of CCC122 using DECam images in $i'g'u'$ bands color channel, respectively. The MUSE FoV ($1\times1 \ arcmin^2$) is shown in green. The dwarf galaxy within the FoV is pointed out as "DW" (see Sect.~\ref{sect:dwarf}). A scale bar of 20'' is shown, which is equivalent to equivalent to 4.4~kpc at its distance ($D\simeq45.5$\,Mpc).}
     \label{fig:CCC122}
\end{figure}

The sample comprises eight S0 galaxies: four in the Centaurus Cluster (CCC\,43, 122, 137, and 158), at a distance of $\simeq48.7$ Mpc, and four in isolated environments (2MIG\,445, 1546, 1814, and 131), at distances of 60--160 Mpc. Their stellar masses range from $\log(M_{\star}/\mathrm{M}_{\odot})=10.6$ to 11.6. Details of the data reduction are provided by \cite{coccato2020}, while the star formation histories of their bulges, discs, and lenses were investigated by \cite{johnston2021} using \texttt{BUDDI}.

We selected CCC\,122 from this sample to test \texttt{BUDDI}-GC, based on the residual point-like sources visible in the unsharp-masked images presented in Fig.~6 of \cite{johnston2021}, suggesting a potentially rich GC system within the MUSE field of view (FoV). Figure~\ref{fig:CCC122} shows its surrounding environment using archival DECam $i'g'u'$ images retrieved from the Astro Data Lab platform \citep{fitzpatrick2014,nikutta2020}, with the MUSE FoV indicated by a green square. The MUSE observations comprise six 850\,s exposures on target and three 80\,s sky exposures, corresponding to a total on-source integration time of 1.42\,h. Throughout this work, we adopt a distance of 45.5\,Mpc and a redshift of $z=0.012882\pm0.000011$ for CCC\,122.

\section{Methodology}
\label{sect:method}

\begin{figure*}[htpb]
     \centering
     \includegraphics[width=0.9\textwidth]{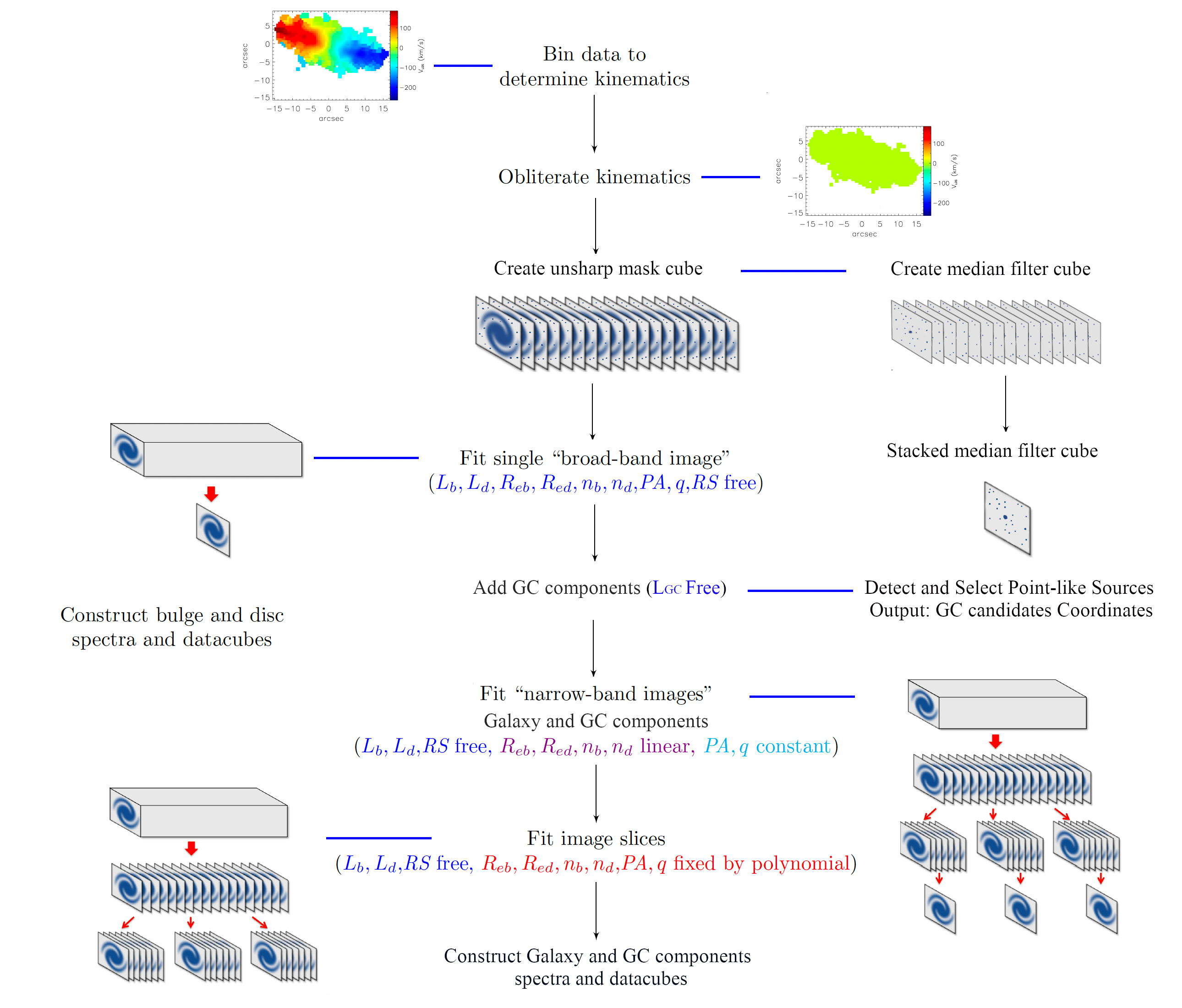}
    \caption{\texttt{BUDDI}-GC diagram workflow. The newly added steps comes below the obliteration of the kinematics in the original BUDDI pipeline, they are: unsharp mask, median filter and point-like source selection (GC candidates). After adding the GC candidates as PSF profiles, together with the main galaxy's structures as S\'ersic profiles, the fitting procedure continues as the standard \texttt{BUDDI} workflow. See Section \ref{sect:method} for details.}
     \label{fig:BUDDI_GC_diagram}
\end{figure*}

In order to incorporate the extraction of one-dimensional spectra for GCs, we introduce several additional steps into the main \texttt{BUDDI} pipeline (Figure~\ref{fig:BUDDI_GC_diagram}). Since GCs are faint point-like sources whose signal-to-noise ratio is significantly lower than that of the underlying galaxy light, dedicated procedures are required to detect them and preserve their flux during the decomposition process. We therefore implement two additional stages that enhance the visibility of GC candidates while minimizing contamination from the host galaxy. In this section first we describe the original \texttt{BUDDI} software in Sect. \ref{sect:orig_buddi} and in Sections \ref{sect:buddi_gc_step1}, \ref{sect:buddi_gc_step2} and \ref{sect:buddi_gc_step3} the new \texttt{BUDDI}-GC implementation. 

\subsection{Brief outline of \texttt{BUDDI} software}
\label{sect:orig_buddi}
In \cite{johnston2017}, the \texttt{BUDDI} software was developed and used on the IFU data from the Sloan Digital Sky Survey-IV Mapping Nearby Galaxies at APO \citep[MANGA,][]{bundy2015} survey. \texttt{BUDDI} was later modified and applied to MUSE data of the cD galaxy NGC3311 in \cite{johnston2018}. We briefly describe this software below, for more details please refer to \citep{johnston2017,johnston2021}. 

The \texttt{BUDDI} software exploits the full spatial and spectroscopic information contained in an IFU datacube to construct wavelength dependent models of the different axisymmetric structural components of a galaxy. Importantly, \texttt{BUDDI} does not require prior assumptions about the stellar populations, or the flux and mass fractions of the individual components. Instead, it implements an iterative fitting procedure based on a modified version of \texttt{GALFIT} \citep{peng2002,peng2010}, namely \texttt{GALFITM} \citep{haussler2013,vika2013,haussler2022}, and performs a simultaneous multi-wavelength fit to all image slices of the datacube.

Several preprocessing steps are required before modelling a galaxy. These include the creation of bad-pixel and variance (sigma) datacubes, the construction of masks to exclude bright foreground or background sources that could bias the fit, and the generation of an appropriate point spread function (PSF) model to match the observational conditions of both the science or sky exposures. In addition, the stellar kinematics must be removed from the datacube prior to fitting, since \texttt{GALFITM} assumes intrinsically symmetric light distributions. If uncorrected, rotational motions and velocity dispersion introduce wavelength shifts between image slices that can affect the recovered component spectra (see Sections 4.1 and 4.2 of \citealt{johnston2021} for details).

In brief, the iterative fitting procedure consists of three main phases.
\begin{enumerate}[label=\roman*.]
\item White-light image fitting: The datacube is collapsed into a single white-light image by taking the median along the wavelength axis, and this image is fitted using \texttt{GALFITM}. This initial step (user dependent) determines the number of structural components required to model the galaxy and provides the starting values for their light-profile parameters, including the centroid ($x$, $y$), integrated magnitude ($mag$), effective radius ($R_{\rm eff}$), S\'ersic index ($n$), axis ratio ($q$), and position angle ($PA$). Since these initial parameters can influence the final decomposition, this stage represents the main source of user-dependent bias in the \texttt{BUDDI} workflow. It is therefore recommended to iterate this fit until the residual image shows no significant axisymmetric structures remaining. The quality of the final model depends on the characteristics of the datacube, including its spatial resolution, exposure time, seeing conditions, and signal-to-noise ratio (see Section 4.3 of \citealt{johnston2021}).

\item Narrow-band image fitting: The original datacube is divided along the wavelength axis to produce a series of narrow-band images spanning the full spectral range. The wavelength bin size is chosen to provide sufficient signal-to-noise while preserving an adequate sampling of the spectral variation. These images are then fit simultaneously with \texttt{GALFITM} to constrain how the structural parameters of each galaxy component vary with wavelength. An initial fit uses the best-fitting white-light model as the starting point, allowing all parameters to vary entirely freely. From these values, the user has to decide what degree of freedom to assign to each parameter. In a second iteration, only the integrated magnitude ($mag$) remains entirely free, while the remaining structural parameters are fit as smooth functions of wavelength following the degree of freedom decided in the previous step, using Chebyshev polynomials implemented within \texttt{GALFITM} (see Section 4.4 of \citealt{johnston2021}). 

\item Image-slice fitting: The final stage consists of fitting every image slice of the datacube to extract clean spectra for the individual structural components of the galaxy. To reduce the computational cost and guarantee consistency across bands in all wavelengths, GALFITM uses the best-fitting narrow-band model from the previous step as the starting point, but, crucially, fixes the structural parameters (Reff, n, q, and PA) at the values computed from the chebishev polynomials of the narrow-band fit, at the exact wavelength of each image slice. This ensures smooth wavelength-dependent variations while providing stable and reliable fits for the lower signal-to-noise individual slices, which in turn improves the magnitude fit values.  The integrated magnitudes (mag) of each component are started from interpolated values, following the polynomial of the narrow-band fit, but are allowed to vary freely in every slice, there by recovering the total flux as a function of wavelength. The resulting flux measurements are then combined to construct clean one-dimensional spectra for each galaxy component \citep[see Section 4.5 of][]{johnston2021}.
\end{enumerate}

As another output of these fits, each image slice produces a set of subcomponent images, including the best fitting model, the individual fit components, the residual image, and the sky model. These are subsequently assembled into their corresponding datacubes. The final outputs of \texttt{BUDDI} include the decomposed datacubes and one dimensional integrated spectra for each structural component of the galaxy, together with the best-fitting model, residual, and sky datacubes. The residuals are left over after subtracting the best fit model, including the sky from the original datacube, and reveal any faint structures not included in the fit such as, spirals, bars, shells, tidal tails, or globular clusters.

\subsection{\texttt{BUDDI}-GC: Unsharp-mask and median-filter datacubes Step}
\label{sect:buddi_gc_step1}
\begin{figure*}[t]
\includegraphics[width=\linewidth]{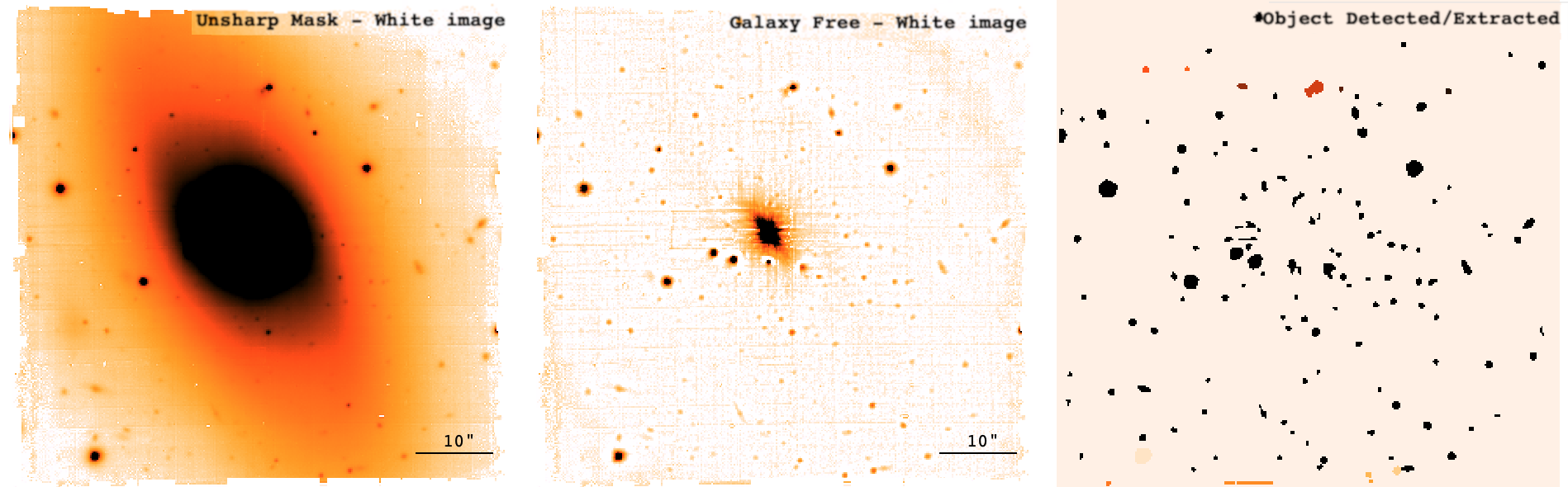}
    \caption{Processing steps for the detection of globular cluster candidates. Left: white-light image of the unsharp-mask datacube. Middle: white-light image of the median-filtered datacube, used for source detection and photometric extraction with \texttt{SExtractor}. Right: \texttt{SEGMENTATION} check image produced by \texttt{SExtractor}, identifying all detected sources. A scale bar of 10'' is shown, which is equivalent to 2.2~kpc at its distance ($D\simeq45.5$\,Mpc).}
     \label{fig:images_detection}
\end{figure*}

To enhance the visibility of potential GCs against the bright diffuse galaxy background, we implement a multi-step spatial filtering procedure prior to the source detection stage. First, the MUSE datacube is smoothed following the original \texttt{BUDDI} preprocessing procedure, which suppresses the galaxy's kinematic signatures (see Sect \ref{sect:orig_buddi}, that we include again before fitting the output \texttt{BUDDI}-GC spectra with \texttt{pPXF}). We then apply an unsharp mask to each wavelength slice independently, using the IDL implementation with an amount of 1 and a smoothing radius of 1 pixel. This operation enhances small-scale spatial features relative to the smooth galaxy light. The resulting unsharp-masked datacube is illustrated in the left panel of Figure~\ref{fig:images_detection}. Although this step enhances compact features, the residual diffuse galaxy emission still limits the identification of faint point sources, particularly in the central regions.

To further suppress the large-scale galaxy emission, we apply a median filter with a radius of 7 pixels to each wavelength slice of the unsharp-masked datacube. We empirically found this filter scale to provide a suitable compromise between removing the diffuse galaxy background and preserving the spatially compact sources of interest. The resulting median-filtered cube is then subtracted from the unsharp-masked cube, producing a residual datacube in which compact sources are enhanced relative to the surrounding galaxy light. The middle panel of Figure~\ref{fig:images_detection} shows the corresponding white-light image, obtained by collapsing the residual datacube along the wavelength axis. In this image, numerous faint point-like sources become more readily identifiable as GC candidates. Their detected positions are subsequently used as input for the \texttt{BUDDI}-GC workflow.

\subsection{\texttt{BUDDI}-GC: Detection and Extraction of Point-like Sources}
\label{sect:buddi_gc_step2}
Point-source detection and extraction were performed on the median filtered white-light image (Figure~\ref{fig:images_detection}, middle panel) using \texttt{SExtractor} \citep{Bertin96}. For each detected source, we measured \texttt{X\_IMAGE}, \texttt{Y\_IMAGE}, \texttt{MAG\_AUTO}, \texttt{FLUX\_RADIUS}, \texttt{ELLIPTICITY}, \texttt{FWHM\_IMAGE}, \texttt{CLASS\_STAR}, and \texttt{FLAGS}. Both \texttt{DETECT\_THRESH} and \texttt{ANALYSIS\_THRESH} were set to 2.5, yielding 132 detections. This threshold was empirically adopted as a compromise between detecting faint compact sources and minimizing spurious detections across the FoV. Lower thresholds resulted in a substantial increase in spurious detections, many of which had very low S/N. The adopted threshold therefore provides an initial selection of sources with sufficient S/N for subsequent processing within the \texttt{BUDDI}-GC workflow, while also preventing the bright residual emission at the galaxy centre from being identified as an individual source. The corresponding \texttt{SExtractor} segmentation map is shown in the right panel of Figure~\ref{fig:images_detection}.

The source catalog is then automatically processed to generate an initial list of point-like candidates. By default, we adopt \texttt{FLAGS} $\leq 3$, \texttt{ELLIPTICITY} $\leq 0.2$, and $0.8 \leq$ \texttt{FLUX\_RADIUS} $\leq 1.7$. These selection criteria, as well as the \texttt{SExtractor} detection and extraction parameters, can be adjusted by the user to account for differences in the original datacube properties, such as exposure time and seeing conditions. In particular, we recommend retaining \texttt{FLAGS} $\leq 3$ to minimize the inclusion of sources with unreliable photometric measurements, while the appropriate cuts on \texttt{ELLIPTICITY}, \texttt{FLUX\_RADIUS}, and \texttt{FWHM\_IMAGE} should be determined according to the characteristics of the PSF. Additional constraints based on \texttt{CLASS\_STAR} and \texttt{FWHM\_IMAGE} can also be applied when appropriate. In our case, however, these parameters were not included in the final selection, as they did not significantly affect the resulting candidate sample.

Although \texttt{MAG\_AUTO} measurements do not provide reliable total magnitudes because of the strong galaxy background, they are used to impose a practical faint-end selection limit. This step is important because \texttt{BUDDI}, through \texttt{GALFITM}, simultaneously models the galaxy components with S\'ersic profiles and the GC candidates with PSF profiles, both in the narrow-band images and in individual wavelength slices. Consequently, candidate sources must have sufficient S/N for the fitting procedure to converge reliably. During pipeline development, objects that repeatedly failed to converge were iteratively removed by adopting increasingly brighter \texttt{MAG\_AUTO} limits.

After applying these selection criteria, a final sample of 57 point-source candidates was retained from the initial 132 detections. A small number of foreground stars were intentionally included to evaluate the quality of the extracted spectra (see Section~\ref{sect:stars}). The subsequent classification analysis is presented in Section~\ref{sect:results}.

\subsection{\texttt{BUDDI}-GC: Adding Point-like Sources Components to \texttt{BUDDI} Step}
\label{sect:buddi_gc_step3}
The unsharp-mask white-light image is used as the input datacube for modelling the galaxy light distribution, the reason for this is to preserve the GC-candidate flux when simultaneously fitting the galaxies and point-like sources components. As described in Section~\ref{sect:orig_buddi} (step i.), this stage determines the number and type of analytical functions required to reproduce the galaxy morphology. Since the functions implemented in \texttt{GALFITM} model only axisymmetric structures, the fitting procedure is iterated until the residual image contains no significant axisymmetric features, leaving only faint non-axisymmetric structures and small-scale residuals. The galaxy components and structural components for the galaxy itself are in agreement of what was found by \cite{johnston2021}.

For CCC\,122, the optimal model consists of three S\'ersic components, corresponding to the disk, bulge, and lens. The resulting decomposition is shown in Figure~\ref{fig:output_model}. A detailed discussion of the stellar populations and kinematics derived from these components is presented by \citet{johnston2021}.

Once the galaxy model is established, the final catalog of point source candidates is incorporated into the fitting procedure. Their \texttt{X\_IMAGE} and \texttt{Y\_IMAGE} coordinates are automatically used to generate the corresponding \texttt{GALFITM} \texttt{feedme} file, adding one PSF component for each candidate object. For CCC\,122, the final model simultaneously fits three S\'ersic components, one sky component, and 57 PSF components. The standard \texttt{BUDDI} workflow proceeds (steps ii. and iii., see Sect.~\ref{sect:data}), adapting every step to handle PSF profiles in the execution to finally produce the decomposed datacubes and one-dimensional spectra of the galaxy components and point-like sources. The computation time to fit 3 S\'ersic and 57 PSF components depends on the processing power of the server, parallelizing in a simple Server it lasts days. We expect the time to be reduced significantly in case of using a more powerful Server.

\section{Results}
\label{sect:results}
In this section, we present the results obtained with the \texttt{BUDDI}-GC pipeline when applied to the lenticular galaxy CCC\,122. We fit three main galaxy structures, following the work in \citet{johnston2021}: disc, bulge and lens. The lens is a component with intermediate morphology between bulges and discs, but with a flatter surface brightness profiles and sharp edges than discs \citep{kormendy1979,Laurikainen2005}.

\begin{figure*}[htpb]
     \centering
     \includegraphics[width=\linewidth]{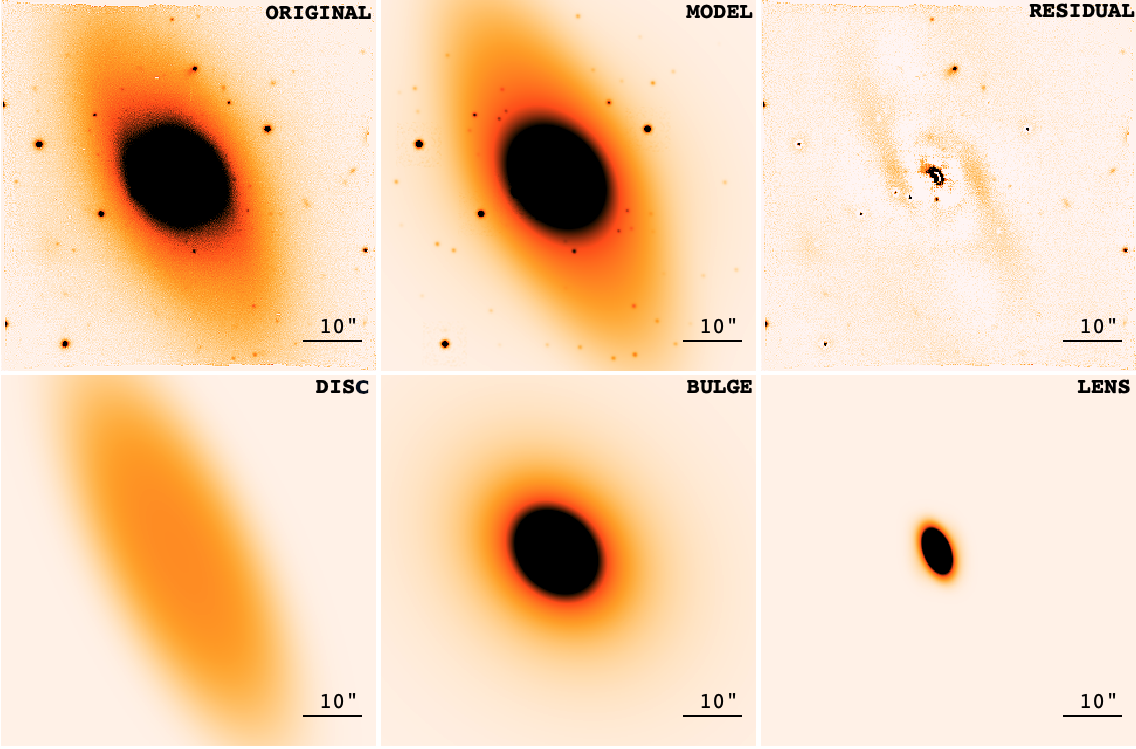}
    \caption{Output products of the \texttt{BUDDI}-GC pipeline applied to CCC\,122. The images show the wavelength slice at $\lambda= 6475 \AA$, displayed with the same image scale and contrast. From left to right, the top row presents the original datacube, the best-fitting model (three S\'ersic galaxy components and 57 PSF components), and the residual datacube. In the latter, it is worth noticing the visible faint spiral arms. The bottom row shows the decomposed galaxy components: disc, bulge, and lens. With a length scale of 10'', equivalent to 2.5~kpc at its distance ($D\simeq45.5$\,Mpc).}
     \label{fig:output_model}
\end{figure*}

The software produces the following data products:
\begin{itemize}[noitemsep]
\item Decomposed datacubes and one-dimensional integrated spectra for the three structural components of the galaxy (disc, bulge, and lens).
\item One-dimensional spectra for the 57 candidate point-like sources modelled with PSF profiles.
\item The original science datacube (kinematics-obliterated).
\item The best-fitting model datacube, containing both the galaxy components and the PSF models.
\item The residual datacube.
\end{itemize}

Figure~\ref{fig:output_model} illustrates these products at the wavelength slice of $\lambda= 6475 \AA$. The original datacube, best-fitting model, and residual are shown in the top row from left to right, respectively, using the same image scale and contrast.

The residual datacube is dominated by faint non-axisymmetric structures within the galaxy, consistent with those reported by \citet{johnston2021} (their Figure~9), where they explicitly mention the presence of spiral arms that are prominent in the inner and outer region of this galaxy. Additionally, it has residual emission associated with the central regions of some foreground stars and a few background sources within the MUSE FoV. The second row presents the three decomposed galaxy components: disc, bulge, and lens, respectively. In \citet{johnston2021}, based on their light profile model (Appendix A), the authors suggest that the inner spiral arms may lie within the component identified as the lens. Furthermore, their Fig. 5 shows that the inner region exhibits distinct kinematic properties. This raises the possibility that the component identified as the lens in this galaxy may actually be an inner disc \citep[e.g.][]{Laurikainen2005}.

Overall, the model provides an excellent reconstruction of the galaxy light distribution, leaving only low-level residuals across most of the FoV (Figure~\ref{fig:output_model}, upper-right panel). The largest residuals are confined to the cores of a small number of bright foreground stars, where the adopted PSF model does not fully reproduce the observed light profile. We used the same PSF model as in \citet{johnston2021}. Furthermore, our derived galaxy component' kinematic and structural parameters results are consistent with them within 2\%. The radial velocity, velocity dispersion, best-fitting redshift and S/N for each component are:
\begin{itemize}
    \item Disc: $RV=3746\pm4\,{\rm km\,s^{-1}}$, $\sigma=259\pm5\,{\rm km\,s^{-1}}$, best-fitting redshift $z = 0.012497 \pm 0.000015$ and S/N=97.4.\\
    \item Bulge: $RV=3774\pm6\,{\rm km\,s^{-1}}$, $\sigma=277\pm6\,{\rm km\,s^{-1}}$, best-fitting redshift $z = 0.012588\pm 0.00002$ and S/N=75.8.\\
    \item Lens: $RV=3740\pm11\,{\rm km\,s^{-1}}$, $\sigma=249\pm12\,{\rm km\,s^{-1}}$, best-fitting redshift $z = 0.012476 \pm 0.000037$ and S/N=20.3.
\end{itemize}

\subsection{GC Candidates Spectra}
\label{sect:GC_class}
The one-dimensional spectra extracted for the 57 point-like sources were analyzed to determine their nature through measurements of their line-of-sight velocities (LOSVs). We first corrected for "obliterate kinematics" step performed with \texttt{BUDDI}-GC (see Sect.\ref{sect:orig_buddi} and Fig. \ref{fig:BUDDI_GC_diagram}) that affects the LOSVs. After that, we measured RVs using the Python implementation of the Penalized Pixel-Fitting method \citep[\texttt{pPXF};][]{capellari2004,capellari2017}, which performs full-spectrum fitting by convolving a weighted combination of stellar templates with a parametric line-of-sight velocity distribution (LOSVD) described by a Gauss--Hermite series.

As stellar templates, we used the extended medium resolution Isaac Newton Telescope Library of Empirical Spectra \citep[E-MILES;][]{vazdekis2010,vazdekis2016}, which covers the wavelength range 1680 - 50000~$\AA$. The E-MILES's FWHM is the same as MUSE ($\sim$2.5). We adopted single stellar population (SSP) models based on the BaSTI isochrones \citep{pietrinferni2004, pietrinferni2006} spanning ages from 30~Myr to 14~Gyr and metallicities of $-2.27 \leq {\rm [M/H]} \leq +0.04$. A Milky Way-like bimodal IMF with a high-mass slope of 1.30 was adopted \citep{vazdekis1996}. The spectra were fitted over the wavelength range 4800 - 7000~$\AA$, which includes the prominent absorption features H$\beta$, Mg\,$b$, Fe5270, Fe5335, Na\,D, and H$\alpha$. The Ca\,II triplet region was excluded because of strong residual sky emission. 

Based on the recovered radial velocities, the presence of characteristic absorption features, and the quality of the extracted spectra, the 57 point-like sources were classified into four categories: GC candidates, foreground stars, likely background galaxies, and unclassified sources for which no reliable spectral solution could be obtained. We based the classification scheme taking into account the galaxy's central velocity and velocity dispersion ($RV_{gal,disc}\sim3750$ $\sigma_{gal,disc}\sim260~{\rm km\,s^{-1}}$, respectively, see Sect.\ref{sect:results}) as a guide as to whether the objects are bounded to CCC\,122 or not. In the case the object's radial velocity is within $\sigma_{galaxy}$, then they are considered part of the galaxy and not a foreground or background object. A similar approach has been used in the literature, e.g. \cite{fahrion2020,fahrion2025}.

The intrinsic velocity dispersion of GCs, typically $\sim20\,{\rm km\,s^{-1}}$ \citep[e.g.][]{fahrion2020,chaturvedi22}, is well below the spectral resolution of MUSE ($\sim80\,{\rm km\,s^{-1}}$). Consequently, the intrinsic velocity dispersion of the GCs is not expected to be resolved. The measured velocity dispersions are comparable to those of the galaxy components ($\sigma\simeq 260\,{\rm km\,s^{-1}}$, see Sect.~\ref{sect:results}), indicating that the observed line broadening is dominated by the instrumental line-spread function and the spectral fitting procedure rather than by the intrinsic kinematics of the GCs. 

For the objects classified as GC candidates that comply the above criterion, we further divided them into three classes (GC-A,-B,-C) according to the number and quality of the detected absorption features and the overall spectral S/N.  

The following list shows the classification for the 57 objects extracted with \textsc{BUDDI}-GC,

\begin{itemize}
\item Globular cluster candidates (28 objects; Section~\ref{sect:section_perfmodel}). 
    \begin{itemize}
    \item GC-A (10 objects): High-confidence candidates displaying clear detections of the principal absorption features (H$\beta$, Mg\,$b$, Fe5270, Fe5335, Na\,D, and H$\alpha$). This group includes one candidate whose radial velocity differs significantly from the systemic velocity of CCC~122, suggesting a possible association with a nearby dwarf companion galaxy (see Sect.\ref{sect:dwarf}).    
    \item GC-B (9 objects): Intermediate-confidence candidates exhibiting at least two clearly detected absorption features, providing reliable spectroscopic evidence for their GC nature.   
    \item GC-C (9 objects): Tentative candidates showing only one clearly detected absorption feature and/or spectra with $S/N \leq 4$. Their classification remains uncertain and requires deeper spectroscopy for confirmation.
    \end{itemize}
\item Foreground stars (8 objects): Seven objects were spectroscopically confirmed and have counterparts in \textit{Gaia} DR3. The remaining faint source lacks a \textit{Gaia} counterpart but displays the characteristic absorption-line spectrum of a Galactic foreground star.
\item Likely background galaxies (Bkg-G; 6 objects): Objects identified through their large recession velocities and spectral characteristics inconsistent with GCs or Galactic stars.
\item Unclassified sources (15 objects): Objects for which the spectral fitting did not converge, primarily because of low signal-to-noise ratios or poor-quality extracted spectra, preventing a reliable radial velocity measurement.
\end{itemize}

\begin{figure}[t]
     \centering
     \includegraphics[width=\linewidth]{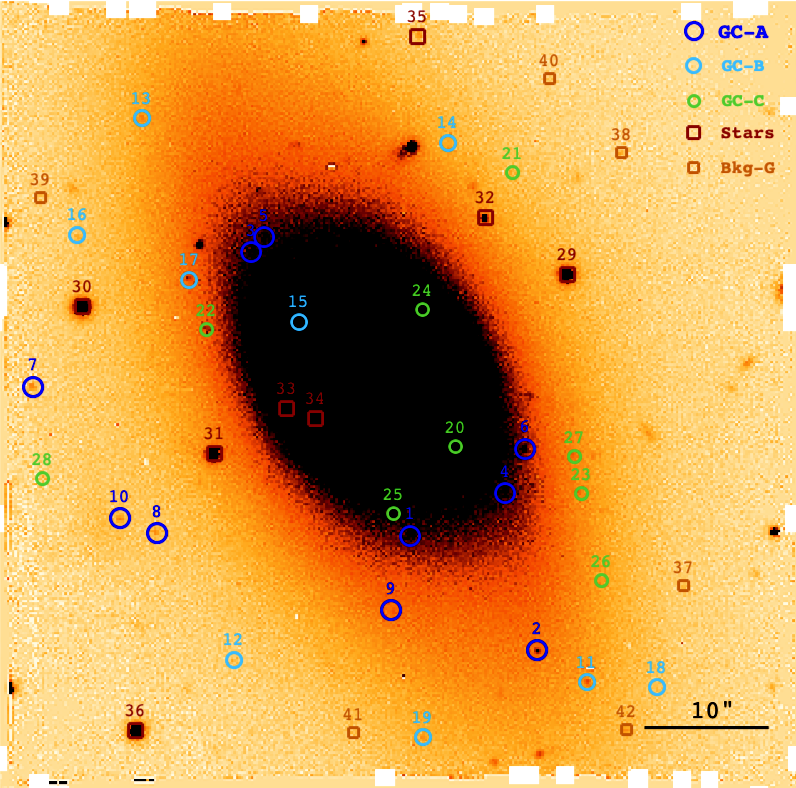}
     \caption{Final spectroscopic classification of the 57 point sources extracted with \texttt{BUDDI}-GC in the MUSE FoV (see Sect.\ref{sect:GC_class}). The image shows the wavelength slice at $\lambda= 6475 \AA$, and its legend is located in top-left side. GC candidates are shown as circles and divided into three confidence classes: high-confidence (GC-A; blue), intermediate-confidence (GC-B; cyan), and tentative (GC-C; green). Foreground stars (dark brown), likely background galaxies (Bkg-G; brown) are shown as squares. The 15 unclassified sources are shown in purple squares, for which no reliable spectroscopic classification could be obtained. With a length scale of 10'', equivalent to 2.2~kpc at its distance ($D\simeq45.5$\,Mpc)}.
     \label{fig:output_model_GC}
\end{figure}

Figure~\ref{fig:output_model_GC} summarizes the final spectroscopic classification of the extracted point sources (57 original candidates). The GC candidates divided in GC-A (blue circles), GC-B (cyan circles), and GC-C (green circles), foreground stars (brown large squares), likely background galaxies (light brown squares). Objects for which no reliable classification could be obtained are shown in small magenta squares. The measured properties of all sources are listed in Table~\ref{tab:objects}, where also the absorption lines present for each source are listed. We measured the S/N in several continuum window, and take the median that is the value reported in the final table for each object, see details in the Appendix \ref{sect:SN_continuum}.

These results demonstrate that the \texttt{BUDDI}-GC extension can successfully disentangle compact sources from the diffuse galaxy light and recover spectra of sufficient quality for spectroscopic classification. This enables the simultaneous decomposition of the host galaxy and the identification of embedded GCs within a single, self-consistent framework.

\subsection{Performance of \texttt{BUDDI}-GC extension}
\label{sect:section_perfmodel}
\begin{figure*}[htpb]
     \centering
     \includegraphics[trim=3.8cm 0cm 3.8cm 1.2cm,clip,width=\textwidth]{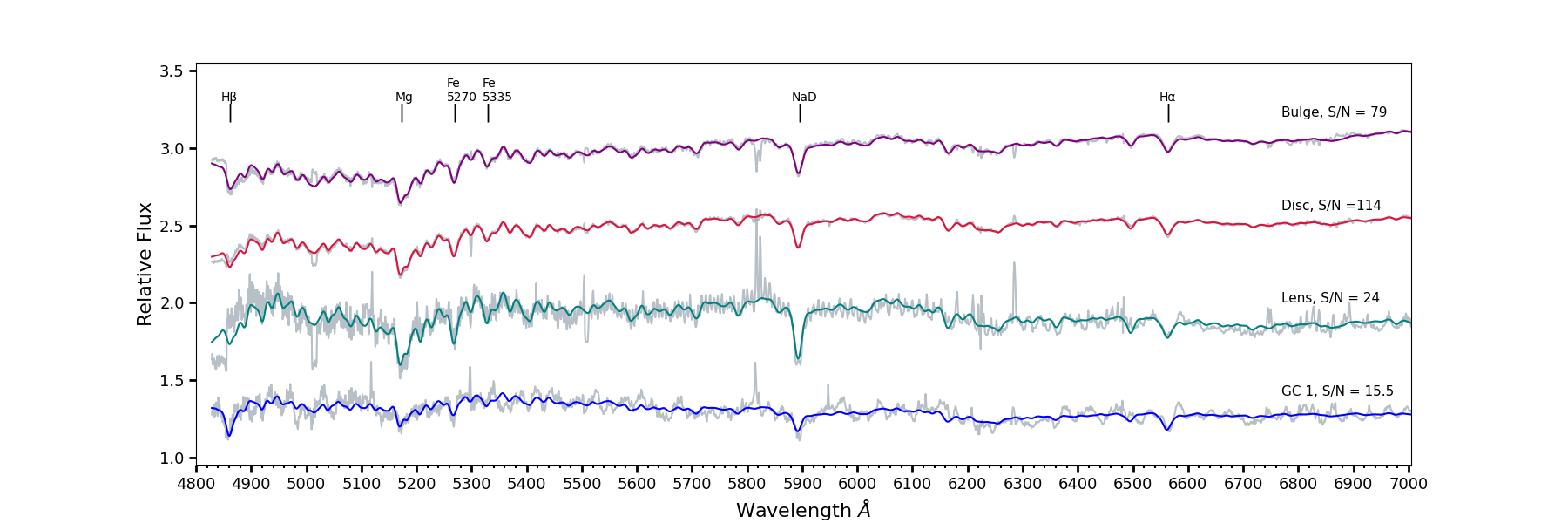}
     \caption{One-dimensional spectra of the three structural components of CCC\,122 (bulge, disc, and lens) together with the highest S/N GC candidate extracted with \texttt{BUDDI}-GC. The observed spectra are shown in grey and the best-fitting \texttt{pPXF} models in color. From top to bottom: bulge (purple), disc (red), lens (green), and GC candidate (blue). At $5800\AA$ is visible an emission sky line.}
     \label{fig:galaxy_spec}
\end{figure*}

\begin{figure*}[htpb]
     \centering
     \includegraphics[trim=3.8cm 0cm 3.8cm 1.2cm,clip,width=\textwidth]{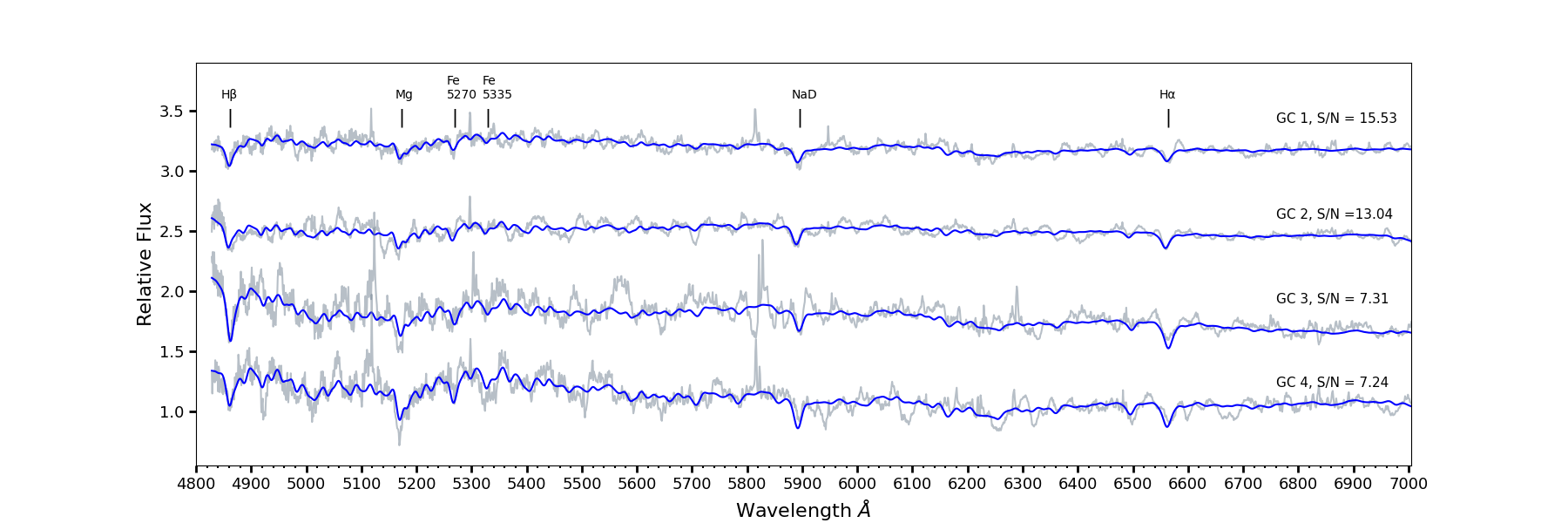}
     \caption{Representative spectra of four GC candidates (GC-A) extracted with \texttt{BUDDI}-GC. The observed spectra are shown in grey and the best-fitting \texttt{pPXF} models in color. Their GC number identification and S/N are indicated in the upper right of each spectra, and their spatial distribution are visible in Fig. \ref{fig:output_model_GC}. At $5800\AA$ is visible an emission sky line.}
     \label{fig:GC_spec}
\end{figure*}

Example spectra are shown in Figures~\ref{fig:galaxy_spec} and \ref{fig:GC_spec}. For visualization purposes, all spectra have been normalized by their median flux. The S/N and the principal absorption features, H$\beta$, Mg\,$b$, Fe5270, Fe5335, Na\,D, and H$\alpha$, are indicated in each panel. 

Figure~\ref{fig:galaxy_spec} compares the spectra of the three galaxy components (disc, bulge, and lens) with that of the highest S/N GC candidate. Figure~\ref{fig:GC_spec} presents a subset of four GC candidate spectra, ordered from highest to lowest S/N. In both figures, the principal absorption features are consistently recovered at the expected wavelengths, demonstrating the quality of the spectral extraction. The relative strengths of these features vary among the spectra, reflecting differences in the underlying stellar populations. In particular, GC\,4 exhibits noticeably stronger metal absorption features than the other displayed GC candidates, qualitatively suggesting a higher metallicity.

The stellar populations of the galaxy components were previously analyzed by \citet{johnston2021}; therefore, we do not repeat that analysis here. Reliable measurements of GC stellar population parameters typically require spectra with $\mathrm{S/N}\gtrsim20$ \citep{fahrion2020}. Among the extracted GC candidates, none of them satisfy this criterion. We attempt to estimate stellar population and color information for the highest S/N GCs (S/N$\simeq$11--16), bearing in mind the limitations of our dataset, see Sect. \ref{sect:sp_sc} for details.

Table~\ref{tab:objects} summarizes the measured properties of all spectra extracted within the MUSE FoV, including GC candidates, foreground stars, background galaxies, the three galaxy components, and the dwarf companion (Sect.~\ref{sect:dwarf}). 

Overall, the recovered spectra demonstrate that \texttt{BUDDI}-GC preserves the principal stellar absorption features of compact sources while effectively removing the underlying galaxy light. The successful recovery of these features, even for sources projected against regions of high galaxy surface brightness, confirms that the decomposition reliably separates the diffuse galaxy emission from unresolved objects, enabling robust measurements of RVs and secure spectroscopic classification. Although the S/N of the present data limits detailed stellar population analyses for most GC candidates, the extracted spectra provide a strong foundation for future studies based on deeper observations and demonstrate the potential of \texttt{BUDDI}-GC for investigating GC systems in IFU surveys.

\subsection{Foreground stars}
\label{sect:stars}
Eight foreground stars were identified within the MUSE FoV and are listed in Table~\ref{tab:objects}. Seven of these objects have counterparts in the Gaia DR3 catalog \citep[][Gaia\,DR3]{gaiaDR3}, with measured parallaxes ($0.10 \lesssim \varpi \lesssim 1.11$ mas) and significant proper motions ($\sim$\,4 - 15 mas\,yr$^{-1}$), confirming their Galactic origin. The faintest star in the sample has no counterpart in Gaia\,DR3 or other major photometric catalogs. The \texttt{BUDDI}-GC pipeline successfully extracted reliable one-dimensional spectra for seven of the eight stars; the remaining object, despite having a Gaia counterpart, was affected by central saturation that prevented a reliable spectral extraction.

Representative spectra of six of the confirmed stars are shown in Fig.~\ref{fig:stars_spec}. The extracted spectra display the characteristic absorption features of late-type stars, including H$\beta$, the Mg\,$b$ triplet, Fe absorption lines, the Na\,D doublet, and H$\alpha$ \citep[e.g.][]{gray2009,blanquezSanchez2006}, common in spectral class type G and K. Their measured RVs, ranging from $-274$ to $359~\mathrm{km\,s^{-1}}$, are consistent with Galactic foreground stars and clearly distinguish them from sources associated with CCC\,122, whose systemic velocity is $\sim3750~\mathrm{km\,s^{-1}}$. The successful recovery of high-quality stellar spectra, even for the faintest source without a Gaia\,DR3 counterpart (S/N $\sim15$), demonstrates the capability of BUDDI-GC to extract reliable spectra of compact sources embedded in the bright stellar background of the host galaxy.

\begin{figure*}[htbp]
     \centering
     \includegraphics[trim=0cm 0cm 0cm 0cm,clip,width=\textwidth]{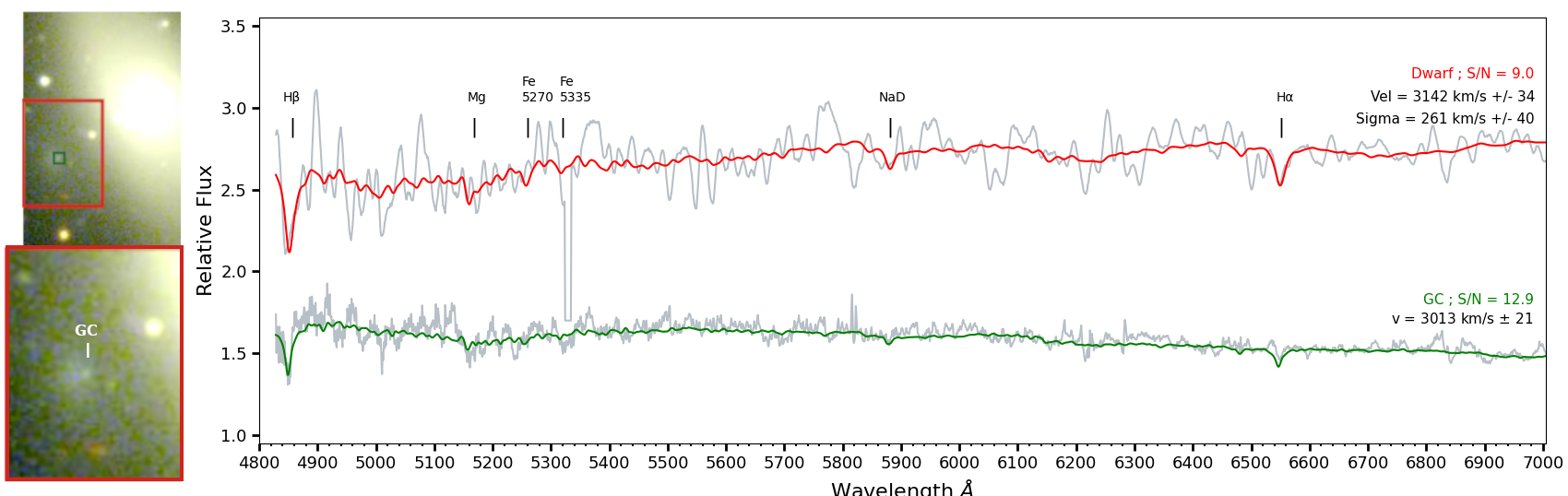}
     \caption{Association between a GC candidate and a nearby dwarf galaxy. The left panel shows a zoomed view of the MUSE field, while the right panel compares the extracted spectra of the dwarf galaxy (red) and the GC candidate (green). Grey lines are the observed spectra.}
     \label{fig:dwarf_GC_spec}
\end{figure*}

\subsection{A GC candidate associated with a dwarf companion}
\label{sect:dwarf}
Among the extracted point-source candidates, one exhibits a LOSV significantly different from the systemic velocity of CCC\,122. While the galaxy components have consistent velocities of $v_{\rm sys}\simeq3740$--$3775~{\rm km\,s^{-1}}$ (Table~\ref{tab:objects}), this candidate has a measured velocity of $3013\pm21~{\rm km\,s^{-1}}$, exceeding the galaxy velocity dispersion ($\sigma_{\rm galaxy}\sim260~{\rm km\,s^{-1}}$) and suggesting it is not gravitationally associated with the main galaxy (Sect.~\ref{sect:GC_class}).

Inspection of the MUSE datacube reveals a faint dwarf galaxy projected nearby (Fig.~\ref{fig:CCC122}), previously identified as C-4-29 by \cite{misgeld2009}. The dwarf lies only $1.5$ arcsec ($\sim330$ pc) from the point source. We extracted its integrated spectrum within an aperture encompassing its stellar body and fitted it using the same \texttt{pPXF} procedure adopted for the GCs. Its measured RV of $3142\pm34~{\rm km\,s^{-1}}$ differs from that of the point source by only $\sim130~{\rm km\,s^{-1}}$, within the estimated dwarf velocity dispersion of $261\pm40~{\rm km\,s^{-1}}$. Both objects are offset by more than $700~{\rm km\,s^{-1}}$ from CCC\,122, suggesting a possible association with the dwarf companion.

Figure~\ref{fig:dwarf_GC_spec} shows the dwarf and GC candidate (left) and their corresponding spectra and \texttt{pPXF} fits (right). Several absorption features, including H$\beta$, Mg\,$b$, Fe5270, Fe5335, Na\,D, and H$\alpha$, are detected at consistent wavelengths, supporting their similar RVs. Although their velocity difference is larger than expected for a bound GC orbiting the dwarf, their close spatial proximity and similar velocities relative to CCC\,122 favor an association with the companion.

The velocities also provide context for their location within the Centaurus cluster. CCC\,122 ($RV\sim3755~{\rm km\,s^{-1}}$) lies between the Cen30 ($\sim3000~{\rm km\,s^{-1}}$) and Cen45 ($\sim4500~{\rm km\,s^{-1}}$) substructures \citep[][see their Fig.~3]{mieske2007}, whereas the dwarf ($\sim3142~{\rm km\,s^{-1}}$) and point source ($\sim3013~{\rm km\,s^{-1}}$) are closer to Cen30. Their velocities are consistent with membership in this substructure, whose reported velocity dispersion ranges from $\sim433$ to $\sim738~{\rm km\,s^{-1}}$, depending on satellite type \citep{stein1997,mieske2007}.

This case demonstrates the capability of \texttt{BUDDI}-GC to identify compact stellar systems associated with multiple galaxies within a single MUSE pointing, extending its potential application to nearby companions beyond the primary target.

\subsection{Spatial distribution of the spectroscopically classified sources}
\label{sect:spatial_distribution}

\begin{figure}[t]
     \centering
     \includegraphics[trim=0.2cm 0.28cm 0.28cm 0.28cm,clip,width=\linewidth]{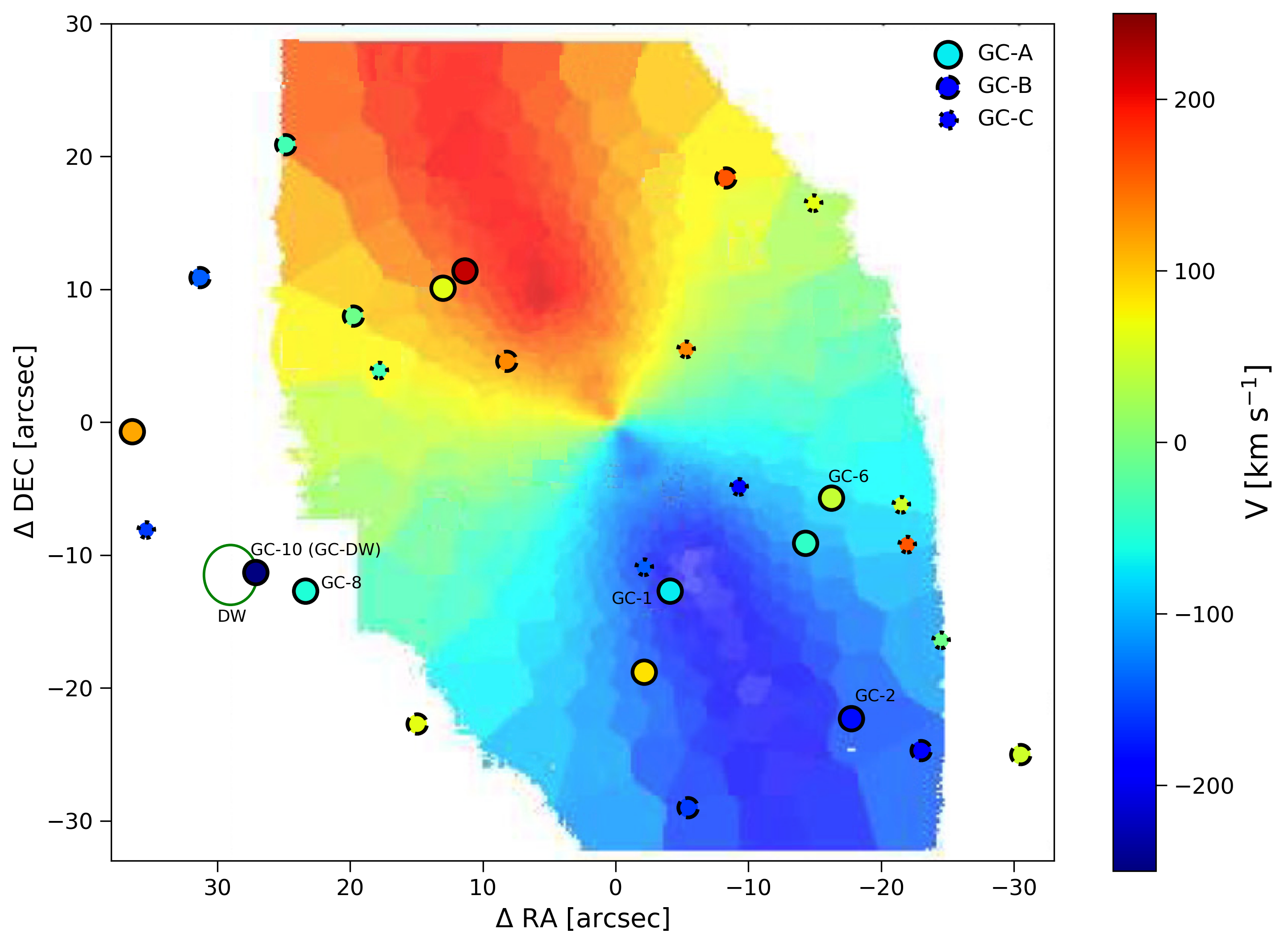}
    \caption{Spatial distribution of the spectroscopically classified GCs (circles) within the MUSE FoV of CCC\,122, superposed on top of the Galaxy's rotation curve of stars. GC candidates are color coded according to their radial velocity relative to the systemic velocity of the galaxy, $\Delta V = V_{\rm LOS}-V_{\rm sys}$. High-confidence (GC-A), intermediate-confidence (GC-B), and tentative (GC-C) candidates are distinguished by different marker styles (bottom legend). The highest S/N GCs are pointed out in the Fig., see Sect.\ref{sect:sp_sc} for a description. The green ellipse labeled DW indicates the projected extent of the nearby dwarf galaxy, while the labeled GC-DW identifies the GC (part of GC-A) whose RV is consistent with association with the dwarf galaxy rather than with CCC\,122 (see Sect.\ref{sect:dwarf} and Fig.\ref{fig:dwarf_GC_spec}).}
     \label{fig:GC_RV}
\end{figure}

The spatial distribution of the 28 spectroscopically classified GC candidates and other identified sources within the MUSE FoV of CCC\,122 is shown in Figure~\ref{fig:GC_RV}. The candidates are overlaid on the stellar rotation curve and color-coded by their velocity offsets relative to the galaxy systemic velocity ($\Delta V = V_{\rm LOS}-V_{\rm sys}$). High-confidence (GC-A), intermediate-confidence (GC-B), and tentative (GC-C) candidates are distinguished by different marker styles.

The candidates exhibit a broad range of positive and negative velocity offsets, with some following the host galaxy's rotation, while others may belong to dynamically distinct components, such as its stellar halo or extended GC system. They are recovered both near the galaxy center and at larger galactocentric distances, demonstrating the ability of \texttt{BUDDI}-GC to extract spectra across different background conditions. Their measured RVs are consistent with the expected velocity distribution of a GC system, providing further validation of the spectral extraction \citep[e.g.][]{Usher2012,escudero2022,lomeli2024,fahrion2025}.

One exception is GC-DW, located within the projected extent of the nearby dwarf galaxy (DW; Fig.~\ref{fig:GC_RV}; Section~\ref{sect:dwarf}). Its RV ($3013\,\mathrm{km\,s^{-1}}$) is significantly offset from that of CCC\,122 ($RV_{\rm disc}=3746\,\mathrm{km\,s^{-1}}$), but consistent with the dwarf's systemic velocity ($3142\,\mathrm{km\,s^{-1}}$), suggesting an association with the companion rather than the main galaxy. This demonstrates the ability of \texttt{BUDDI}-GC to distinguish dynamically independent stellar systems within the same IFU observation.

Although the MUSE FoV limits the present kinematic analysis to the inner regions ($R \lesssim 16\,\mathrm{kpc}$; Fig.~\ref{fig:GC_Rgal}), the recovered spatially resolved RVs demonstrate the potential of \texttt{BUDDI}-GC for investigating GC kinematics, stellar populations, and galaxy assembly over larger galactocentric distances.

\subsection{Exploratory Analysis of Synthetic Colors and Stellar Population}
\label{sect:sp_sc}

To explore the colors and stellar populations of selected GC candidates, we constructed synthetic images from the MUSE datacube using \texttt{mpdaf}, adopting HST/ACS-like F550M, F606W, and F625W filters, approximately corresponding to \(V_{\rm short}\), \(V\), and Sloan \(r\), respectively. Photometry was performed with \texttt{SExtractor} using \texttt{MAG\_AUTO}. Sources were first identified in galaxy-subtracted images and subsequently measured in the original images, retaining the galaxy light. Although this approach facilitates source detection, the background estimation and subtraction by \texttt{SExtractor} may introduce systematic effects, potentially biasing colors toward redder values, particularly in the inner regions. We therefore consider these measurements exploratory. Figure~\ref{fig:GC_sp_colors} shows the spatial distribution of candidates with good-quality magnitudes in all three filters (\texttt{FLAGS} $\leq 3$), color-coded by F550M$-$F625W and F606W$-$F625W. Most candidates exhibit relatively blue colors, with only a few showing redder values.

We further explored their stellar populations by fitting the spectra with \texttt{pPXF}, using SSP templates spanning ages of 1--14 Gyr and metallicities of $-2.27 \leq [M/H] \leq +0.04$. The RV and $\sigma$ were fixed to the values from the previous kinematic analysis, while polynomial degrees of \texttt{degree}$=-1$ and \texttt{mdegree}$=8$ were adopted to account for continuum-shape differences. Template weights were used to estimate the age and metallicity distributions. Given the relatively low continuum S/N (11--16), these estimates are preliminary and should be interpreted as indicative rather than robust constraints.

GC-1 has a median age of 12.4 Gyr and [M/H]$=-1.71$ dex (S/N$=15.53$). Among candidates with reliable photometry (\texttt{FLAGS}$=0$), GC-2 and GC-8 yield ages of 12.6 and 11.6 Gyr and metallicities of $-1.71$ and $-1.35$ dex, respectively (S/N$=13.04$ and 12.61). Their synthetic colors differ markedly: GC-2 is redder (F550M$-$F625W$=0.60$; F606W$-$F625W$=0.44$), whereas GC-8 is bluer ($-0.06$ and $-0.08$, respectively). GC-2 lies along the disc major axis, while GC-8 is closer to its minor axis. For the lower-quality photometric candidates (\texttt{FLAGS}$=3$), GC-6 and GC-10, we obtain median ages of 4 and 7.9 Gyr, respectively, with [M/H]$=-1.71$ dex for both (S/N$=11.47$ and 12.89). Both exhibit relatively blue colors: F550M$-$F625W$=-0.11$ and $0.21$, and F606W$-$F625W$=-0.14$ and $0.09$, respectively. GC-6 is located in the innermost galaxy region, whereas GC-10 is likely associated with the nearby dwarf galaxy (Figures~\ref{fig:GC_RV} and~\ref{fig:GC_sp_colors}).

Overall, the fits suggest predominantly metal-poor and intermediate-to-old stellar populations, broadly consistent with trends observed in GC systems of early-type galaxies \citep[e.g.][]{chiessantos2011,Usher2012,beasley2020,escudero2022,lomeli2024}. However, the limited S/N requires caution when interpreting these estimates.

\section{Discussion and Summary} 
\label{sect:discussion}

In this work we have developed \texttt{BUDDI}-GC, which expands the original \texttt{BUDDI} framework to simultaneously decompose galaxy structural components and embedded point-like sources within a single optimization procedure. The application to CCC\,122 demonstrates the feasibility of the method and provides an opportunity to evaluate its advantages, current limitations, and potential for future integral-field spectroscopic studies.

\subsection{Advantages of simultaneous decomposition}

The extraction of spectra for compact sources embedded within galaxies traditionally requires an estimate of the local galaxy background. While effective where the galaxy light varies smoothly, this approach becomes challenging in regions with steep surface-brightness gradients or complex structural components, where inaccurate background estimates can introduce systematic residuals and affect RV and stellar population measurements.

\texttt{BUDDI}-GC addresses this limitation by simultaneously modelling the diffuse galaxy light and unresolved point sources within a single optimization framework. By incorporating the structural decomposition of the host galaxy, the method accounts for the spatially varying contributions of components such as bulges, discs, and lenses, reducing the dependence of source extraction on local background estimates. The identification of a GC candidate dynamically associated with a nearby dwarf companion further illustrates the potential to separate physically distinct stellar systems within a single IFU observation. Although this work represents a proof of concept based on a single galaxy, \texttt{BUDDI}-GC provides a framework for exploiting larger IFU datasets and investigating the connection between GC systems and the structural and stellar population properties of their host galaxies.

\subsection{Performance and limitations}

Applying \texttt{BUDDI}-GC to the lenticular galaxy CCC\,122 demonstrates the feasibility of simultaneously decomposing the host galaxy and extracting spectra of compact sources within the MUSE FoV. The simultaneous fitting of the bulge, disc, lens, and 57 point-like sources allows the recovery of the extended galaxy components while accounting for the contribution of compact sources. Spectroscopic analysis identified 28 GC candidates, eight foreground stars, and six background galaxies, while 15 sources yielded spectra with insufficient S/N for reliable radial velocity (RV) measurements and secure classification. One of the GC candidates was also found to be dynamically associated with a nearby dwarf companion. Overall, the extracted spectra preserve the main stellar absorption features required for RV measurements and source classification, demonstrating the scientific utility of the method for both compact sources and the host galaxy.

The present application also highlights the limitations imposed by the available data. Although 28 sources were identified as GC candidates, only a subset of their spectra is suitable for detailed stellar population analysis, which typically requires $\mathrm{S/N}\gtrsim20$ for meaningful constraints. An exploratory analysis of synthetic colors and stellar populations using \texttt{pPXF} was nevertheless performed for selected candidates with S/N$\simeq$11--16. The photometry shows that only a few candidates exhibit red colors, while the majority display bluer colors. The preliminary stellar population estimates suggest predominantly intermediate to old ages and metal-poor populations (see Sect. \ref{sect:sp_sc}). However, the available S/N does not allow robust constraints on individual stellar population properties. The candidates also exhibit a broad range of velocity offsets relative to the systemic velocity of CCC\,122, with some showing velocities consistent with the galaxy rotation, while others could belong to a dynamically distinct outer component. These results illustrate the potential of \texttt{BUDDI}-GC to combine spatially resolved spectroscopy, kinematics, and photometry to investigate the association of GC candidates with different host-galaxy components.

An additional advantage of \texttt{BUDDI}-GC is its potential observational efficiency. A single MUSE pointing provides spatially resolved spectroscopy across the entire FoV, allowing multiple GC candidates to be extracted simultaneously while characterizing their host galaxy. Obtaining comparable samples through individual long-slit observations would generally require multiple target configurations and greater observing time, particularly for galaxies hosting rich GC systems. Although multi-object spectrographs also enable simultaneous observations, their efficiency depends on target distribution and fiber or slit allocation constraints. IFU observations therefore offer an efficient approach for studying spatially distributed GC candidates without individual target allocation, while simultaneously probing the underlying galaxy.

Finally, the computational scalability of the current implementation remains to be assessed. Simultaneously fitting multiple compact sources and extended galaxy components increases the number of model parameters and computational cost. Although the present application demonstrates the feasibility of extracting spectra for several dozen sources within a single datacube, its performance for galaxies hosting hundreds of GCs has not yet been systematically tested. Such applications may require more efficient optimization strategies, including automated source grouping, sequential fitting, or parallelization of independent extraction tasks.

\subsection{\texttt{BUDDI}-GC as Complement to Current Techniques}

The spectroscopic characterisation of GCs in external galaxies has employed different observational and extraction strategies, depending on their spatial distribution, the properties of the host galaxy, and the available spectral S/N. For example, \citet{fahrion2020} used MUSE data to identify GC candidates after modelling and subtracting the underlying galaxy light with a Multi-Gaussian Expansion (MGE) model. Individual spectra were subsequently extracted using PSF-weighted apertures and an annular estimate of the local galaxy contribution. Other studies have relied on multi-object or long-slit spectroscopy, extracting spectra through conventional apertures and measuring RVs through cross-correlation with stellar or GC templates \citep[e.g.][]{faifer2011, Usher2012,Veljanoski2014,Vasquez2018,escudero2022,lomeli2024}. GC membership is then generally assessed from the measured line-of-sight velocities, sometimes complemented by photometric information.

These studies demonstrate that reliable GC kinematics can be obtained using different instrumental configurations and extraction techniques. However, a key distinction lies in how the GC spectrum is separated from the surrounding galaxy light. In this context, \texttt{BUDDI}-GC provides a complementary extraction approach rather than an alternative to established spectroscopic analysis methods. Its main distinction is the simultaneous 2D decomposition of the datacube, modelling the spatial and spectral information of the host galaxy and compact sources to recover their individual spectra. This can be particularly useful for GCs projected onto regions with significant galaxy contamination, where conventional aperture extraction and local background subtraction may be less effective. The resulting 1D spectra can subsequently be analysed using established techniques, including cross-correlation for RV measurements and stellar population analysis when the S/N permits.

An additional advantage of \texttt{BUDDI}-GC is its reduced dependence on the preselection of individual spectroscopic targets. Unlike multi-object spectroscopy, which requires candidates to be identified in advance for fiber or slit allocation, IFU observations allow compact sources to be identified and extracted directly from the observed field. This can mitigate target selection biases and potentially provide more complete spectroscopic samples, subject to source-detection and extraction completeness. Furthermore, a single IFU observation can simultaneously provide spectra for multiple GC candidates and characterize the structural components of their host galaxy, making efficient use of observing time. Previous studies have also adapted extraction strategies to challenging targets, including PSF-weighted extraction of compact sources \citep{fahrion2020} and the extraction of multiple bright stars within extended, low-luminosity clusters \citep{Veljanoski2014}. \texttt{BUDDI}-GC extends these approaches by explicitly incorporating the spatial structure of the host galaxy into the simultaneous separation of compact sources and extended components.

Therefore, the main contribution of \texttt{BUDDI}-GC is not a fundamentally different approach to measuring GC kinematics, but an alternative method for recovering the spectra on which these measurements are based. By combining compact-source extraction with the characterization of the host galaxy's structural components, it provides a complementary tool for exploiting IFU observations and maximizing the scientific return of existing and forthcoming spectroscopic datasets.

\subsection{Scientific applications}

The simultaneous recovery of GC spectra and the structural components of their host galaxies provides a framework for investigating the connection between GC systems and galaxy assembly. By measuring the kinematics and stellar population properties of GCs alongside those of the bulge, disc, lens, and other components, \texttt{BUDDI}-GC enables direct comparisons that can help establish whether distinct GC subpopulations are associated with specific structures or formation pathways. Such comparisons offer insights into the roles of mergers, accretion events, and secular processes in galaxy evolution.

The application to CCC\,122 demonstrates the potential of this approach to study GC systems within the structural and dynamical context of their host galaxies. The radial velocities of GC candidates provide an initial assessment of their association with the host, while comparisons with the kinematics of its different components can reveal possible dynamical connections with the bulge, disc, or other structures. Combined with reliable age and metallicity estimates, these measurements could help identify GC subpopulations linked to different formation epochs and evolutionary processes.

Beyond individual galaxies, \texttt{BUDDI}-GC offers a way to exploit current and forthcoming IFU surveys by recovering GCs as additional spectroscopic tracers rather than treating them as contaminants superimposed on the diffuse galaxy light. This is particularly useful in central regions, where complex stellar structures make conventional extraction challenging, and may also enable studies of connections between GC systems and other dense stellar structures, such as nuclear star clusters. Applying the method to larger samples spanning different galaxy masses, morphologies, and environments would allow systematic comparisons of GC properties with the structural and dynamical properties of their hosts, extending GC spectroscopy beyond dedicated surveys and providing new insights into galaxy assembly.

\subsection{Future improvements}

The current implementation of \texttt{BUDDI}-GC provides a foundation for further developments in automation, flexibility, and applicability to a wider range of galaxies and datasets. Key priorities include automating point-source detection and selection to reduce manual intervention, and implementing Bayesian model selection to determine the optimal number of galaxy components and compact sources required to describe a datacube.

Improvements to the instrumental response treatment could further enhance the accuracy of the decomposition. In particular, incorporating a wavelength-dependent and/or spatially varying PSF would provide a more realistic description across the MUSE FoV. Simultaneously modelling or masking nebular emission lines would also extend the method to star-forming galaxies and active galactic nuclei, where emission-line contamination can affect stellar spectral recovery.

The growing availability of spectroscopic and photometric surveys offers new opportunities to expand the application of \texttt{BUDDI}-GC. Existing IFU datasets, including the MUSE archive and PHANGS survey, provide valuable test cases across different galaxy types and environments. Future facilities such as the CSST with its SCam and IFS instruments, ELT and its MOSAIC instrument, together with multi-object spectroscopic surveys like 4MOST, will further expand spectroscopic studies of compact stellar systems, although adapting the method to these data products will require additional modifications. Meanwhile, wide-field surveys such as Rubin Observatory/LSST, Euclid, and the Nancy Grace Roman Space Telescope will provide extensive samples of GC candidates for subsequent spectroscopic follow-up.

Combining wide-field photometric catalogs with IFU and multi-object spectroscopy offers a promising pathway to extend \texttt{BUDDI}-GC from individual galaxies to statistically significant samples. As an immediate next step, we plan to apply the method to a larger sample of lenticular galaxies, investigating the kinematic and stellar population properties of their GC systems in relation to their host galaxies' structural properties and environments. These developments will broaden the scientific scope of \texttt{BUDDI}-GC and enable more comprehensive studies of the connection between GC systems, galaxy structure, and galaxy evolution.

\begin{acknowledgements}
Y.~Ordenes-Brice\~no and E.J.~Johnston acknowledge support from Comit\'e Mixto ESO-Chile. Y.O-B, E.J.J, S.\,Lambert and Y.J. acknowledge support from ANID CATA-BASAL project FB210003. E.J.J was supported by FONDECYT Regular grant number 1262304. A.C. acknowledges the grant 316868/2023-0 of CNPq. B.R.P acknowledges support from grant PID2024-158856NA-I00 funded by Spanish Ministerio de Ciencia e Innovaci\'on MCIN/AEI/10.13039/501100011033 and by “ERDF A way of making Europe. ACS acknowledges support from FAPERGS (grants 23/2551-0001832-2 and 24/2551-0001548-5), CNPq (grants 314301/2021-6, 445231/2024-6, 404233/2024-4 and 312940/2025-4), and CAPES (grant 88887.004427/2024-00). Y.J. acknowledges support from FONDECYT Regular projects 1241426 and 123044, and Millennium Science Initiative Program NCN2024\_112. Nair~A. acknowledges financial support from ANID Doctorado Nacional 2024 project number 21241535.\\
The authors thank the citizens of Chile for their tax contributions to the national development of science and this project.
This research has made use of the NASA/IPAC Extragalactic Database, which is funded by the National Aeronautics and Space Administration and operated by the California Institute of Technology.
This research was based on observations made with ESO Telescopes at the Paranal Observatory under the programme ID 096.B-0325.
This research uses services or data provided by the Astro Data Lab, which is part of the Community Science and Data Center (CSDC) Program of NSF NOIRLab. NOIRLab is operated by the Association of Universities for Research in Astronomy (AURA), Inc. under a cooperative agreement with the U.S. National Science Foundation.  

{\it Facilities:} ESO/MUSE, CTIO/DECam).\\
{\it Software:}\\
\texttt{NumPY/Python3}; \texttt{Pandas/Python3}; \texttt{Scipy/Python3}; \texttt{Sklearn/Python3} \citep[][]{pedregosa2011}
\texttt{Astropy/Python3}  \cite[][]{astropy1,astropy2,astropy3};
\texttt{Matplotlib/Python3} \citep[][]{Hunter2007};
\texttt{Seaborn/Python3}\citep[][]{Waskom2021};
\texttt{TopCat} \citep[][]{taylor2005}

\end{acknowledgements}

\bibliographystyle{aa} 
\bibliography{references} 

\begin{appendix}
\label{sect:appendix}

\section{S/N Measurements in the Spectral Continuum}
\label{sect:SN_continuum}

To measure the S/N of individual objects spectra, we used a continuum window in the wavelength range 4800-7000 \AA, as it follows: 

\begin{itemize}
    \item $4800 - 4850 \AA$
    \item $4910 - 4950 \AA$
    \item $5100 - 5200 \AA$
    \item $5400 - 5500 \AA$
    \item $5600 - 5650 \AA$
    \item $6000 - 6100 \AA$
    \item $6500 - 6600 \AA$
    \item $6800 - 6900 \AA$
\end{itemize}

 A final value for S/N, it's obtained by performing a median over the complete continuum windows, and reported in Table \ref{tab:objects}.

\section{Figure Results (cont.)}
\begin{figure}[htpb]
     \centering
     \includegraphics[trim=1.9cm 0.5cm 2.3cm 2.2cm,clip,width=\linewidth]{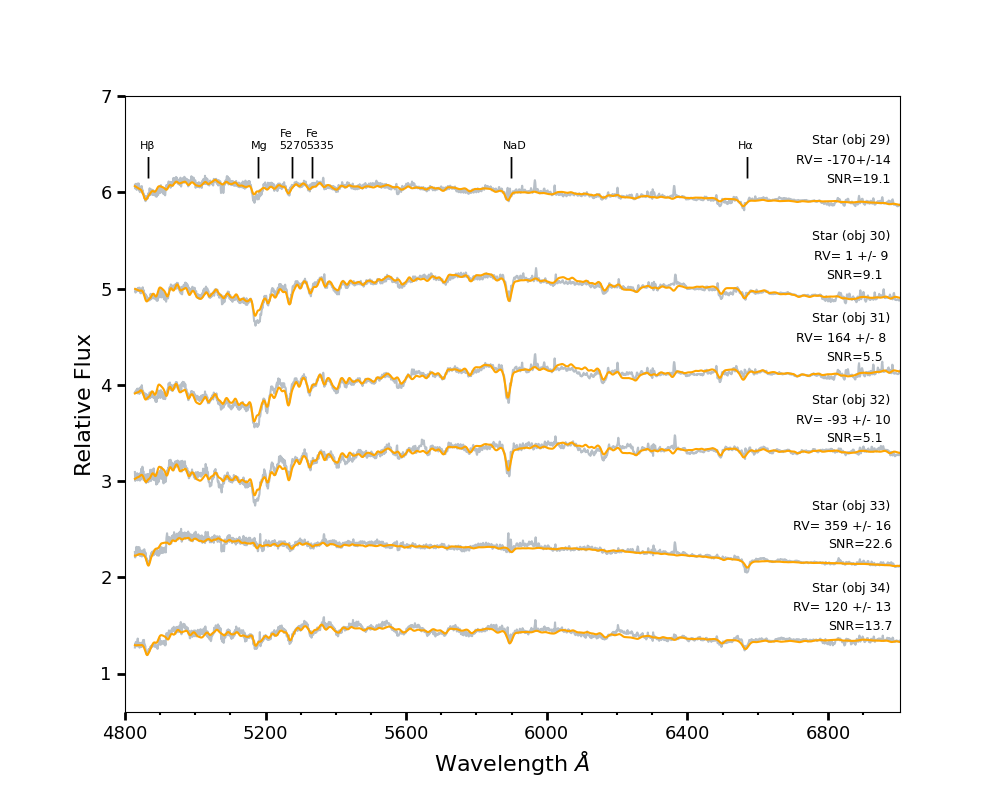}
     \caption{Spectra for six stars in the MUSE FoV. Grey lines show the observed spectra and orange lines the best-fitting \texttt{pPXF} models. In the right hand side of each spectra, the name, radial velocity and S/N are shown. The absorption lines present in their spectra are consisted with spectral classification of G, K type.}
     \label{fig:stars_spec}
\end{figure}

\begin{figure}[htpb]
     \centering
     \includegraphics[trim=1.07cm 0.7cm 2.05cm 1.2cm,clip,width=\linewidth]{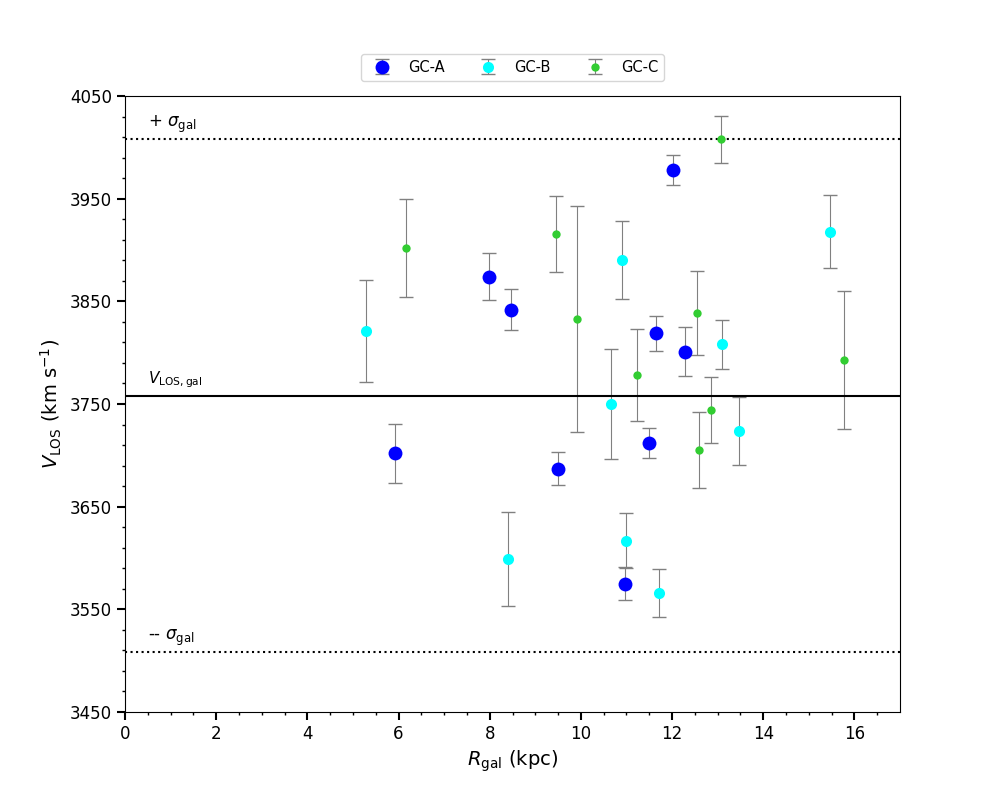}
    \caption{Radial velocity ($V_{LOS}$) vs Galactocentric distance ($R_{gal}$) for the GC candidates: GC-A (blue), GC-B (cyan) and GC-C (green). RV error bars are shown in gray for each object. The CCC\,122's RV is shown in black solid line, and the dispersion velocity  $\pm \,\sigma_{gal}$ in dotted lines. }
     \label{fig:GC_Rgal}
\end{figure}

\begin{figure}[htpb]
     \centering
     \includegraphics[trim=0.2cm 0.28cm 0.28cm 0.28cm,clip,width=0.9\linewidth]{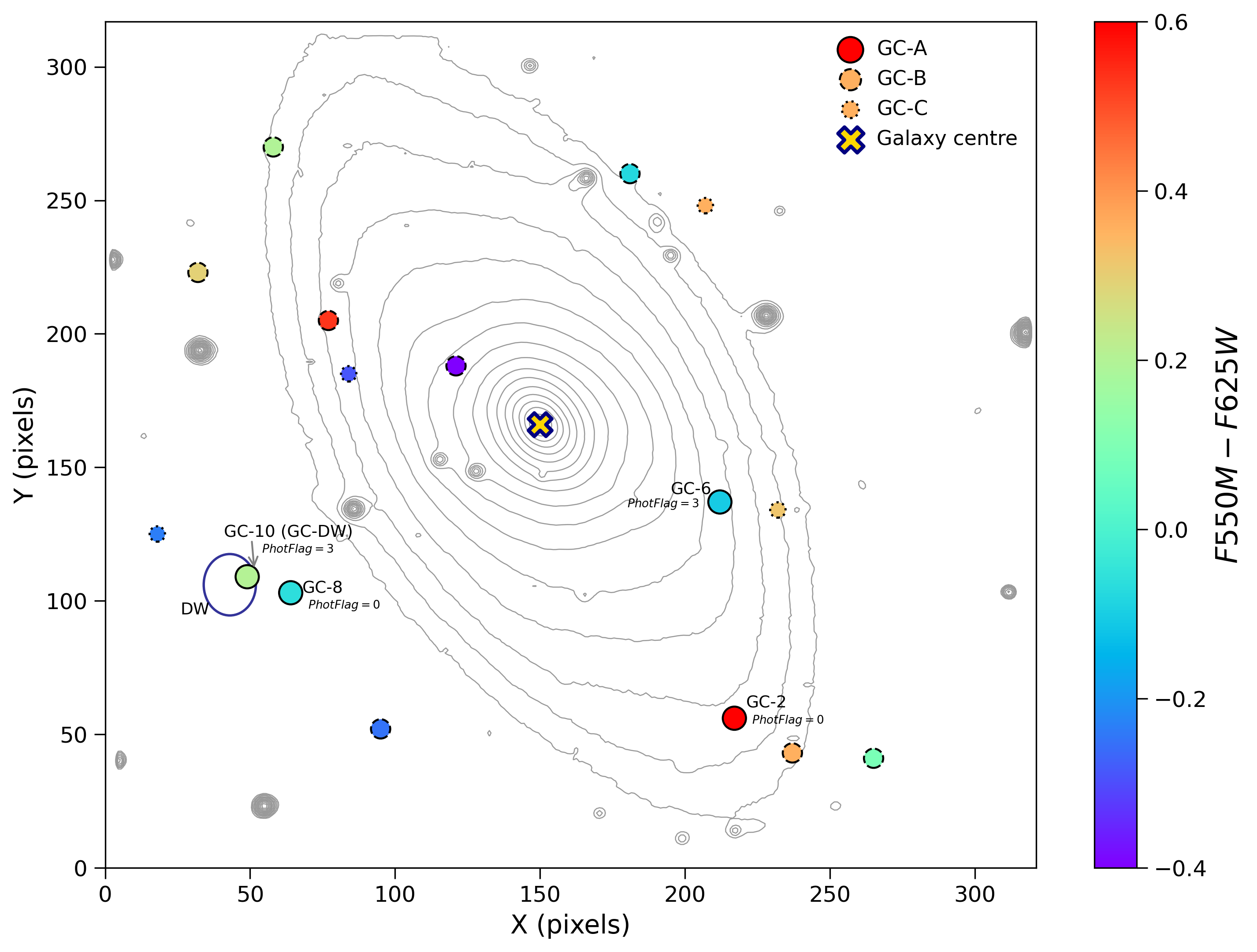}
     \includegraphics[trim=0.2cm 0.28cm 0.28cm 0.28cm,clip,width=0.9\linewidth]{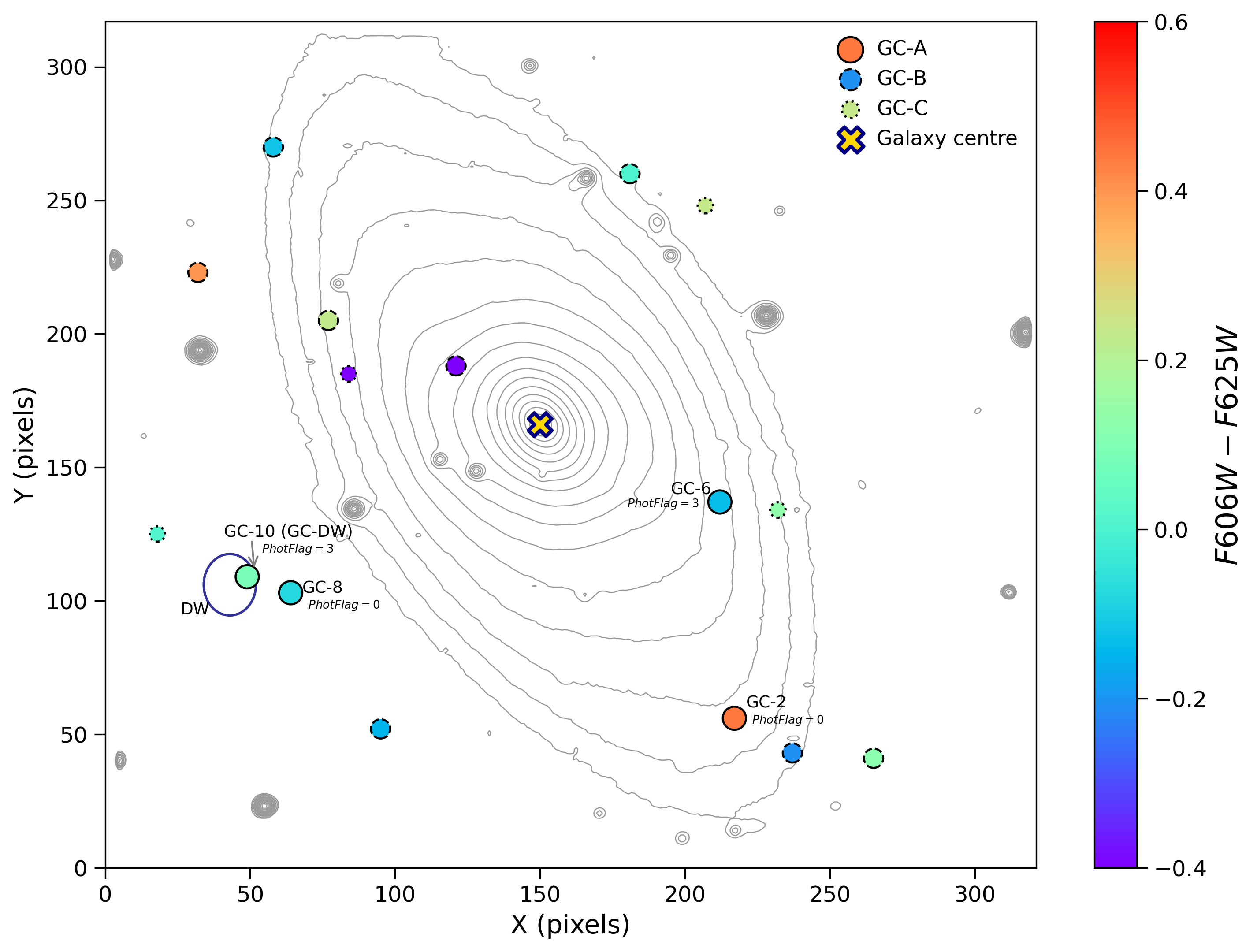}
    \caption{Spatial distribution of the spectroscopically classified GCs (circles) within the MUSE FoV of CCC\,122, superposed on top of the galaxy's isophotal countours. GC candidates are color coded according to colors measured using the synthetic Filter images, top panel $F550M-F625W$ ( $\sim V_{short}-r$) and bottom panel $F606W-F625W$ ($\sim V-r$). Same marker styles as Fig.\ref{fig:GC_RV}. The highest S/N GCs are pointed out, see Sect.\ref{sect:sp_sc} for a description.}
    \label{fig:GC_sp_colors}
\end{figure}

\section{Object Table}
\begin{table*}[htpb]
\centering
\caption{Spectroscopic classification and kinematic properties of the extracted point sources and galaxy components. Comments contain either absorption lines present for GC candidates and likely background galaxies (Bkg-G), and for stars it contains GAIA catalog information for parallax (p:[$mas$]) and proper motion (PM:[$mas\,yr^{-1}$])}
\label{tab:objects}
\begin{tabular}{ccllccl}
\toprule
Object         & Type & RA (J2000)  & Dec (J2000)    & $V_{\rm helio}$ (km\,s$^{-1}$) & S/N & Comments\\
\midrule
CCC\,122-Disc  & G    & 12:49:54.18 & $-$41:16:45.7 & $3746\pm4$   & 97.4 & $\sigma=259\pm5\,{\rm km\,s^{-1}}$\\
CCC\,122-Bulge & G    & 12:49:54.18 & $-$41:16:45.7 & $3774\pm6$   & 75.8 & $\sigma=277\pm6\,{\rm km\,s^{-1}}$ \\
CCC\,122-Lens  & G    & 12:49:54.18 & $-$41:16:45.7 & $3740\pm11$  & 20.3 & $\sigma=249\pm12\,{\rm km\,s^{-1}}$\\
Dwarf Galaxy   & G    & 12:49:56.10 & $-$41:16:57.9  & $3142\pm34$ & 9.0  & $\sigma=261\pm40\,{\rm km\,s^{-1}}$\\
\midrule
  1    &  GC-A  & 12:49:53.90 & $-$41:16:58.4  &  $3687\pm16$       &  15.53  &  {\small $H_\beta$,$Mg$,$Fe5270$,$Fe5335$,$NaD$,$H_\alpha$}  \\
  2    &  GC-A  & 12:49:52.99 & $-$41:17:08.0  &  $3575\pm16$       &  13.04  &  {\small $H_\beta$,$Mg$,$Fe5270$,$Fe5335$,$NaD$,$H_\alpha$} \\
  3    &  GC-A  & 12:49:55.04 & $-$41:16:35.6  &  $3819\pm17$       &  7.31  &  {\small $H_\beta$,$Mg$,$Fe5270$,$Fe5335$,$NaD$,$H_\alpha$}   \\
  4    &  GC-A  & 12:49:53.22 & $-$41:16:54.8  &  $3712\pm15$       &  7.24  &  {\small $H_\beta$,$Mg$,$Fe5270$,$Fe5335$,$NaD$,$H_\alpha$} \\
  5    &  GC-A  & 12:49:54.93 & $-$41:16:34.3  &  $3978 \pm15$      &  8.57  &  {\small $H_\beta$,$Mg$,$Fe5270$,$Fe5335$,$NaD$,$H_\alpha$}  \\
  6    &  GC-A  & 12:49:53.09 & $-$41:16:51.4  &   $3801\pm24$      &  11.47  &  {\small $H_\beta$,$Mg$,$Fe5270$,$NaD$,$H_\alpha$} \\
  7    &  GC-A  & 12:49:56.60 & $-$41:16:46.4  &   $3874\pm23$      &  7.86  &  {\small $H_\beta$,$Mg$,$Fe5270$,$H_\alpha$} \\
  8    &  GC-A  & 12:49:55.73 & $-$41:16:58.4  &   $3702\pm29$      &  12.61  &  {\small $H_\beta$,$Mg$,$Fe5270$,$H_\alpha$} \\
  9    &  GC-A  & 12:49:54.03 & $-$41:17:04.5  &   $3842\pm20$      &  3.36  &  {\small $H_\beta$,$Mg$,$Fe5270$,$NaD$,$H_\alpha$} \\  
 \vspace{0.2cm}
 10    &  GC-A  & 12:49:55.98 & $-$41:16:57.0  &   $3013\pm21$      &  12.89  &  {\small  GC-dwarf; $H_\beta$,$Mg$,$NaD$,$H_\alpha$} \\

 11    &  GC-B  & 12:49:52.64 & $-$41:17:10.4  &  $3566\pm23$       &  10.07  &  {\small $H_\beta$, $Fe5270$,$H_\alpha$} \\
 12    &  GC-B  & 12:49:55.17 & $-$41:17:08.4  &  $3821\pm50$       &   6.85  &  {\small $Mg$,$Fe5270$,$H_\alpha$} \\             
 13    &  GC-B  & 12:49:55.83 & $-$41:16:24.8  &  $3724\pm33$       &   5.07   &  {\small $Mg$,$Fe5270$} \\
 14    &  GC-B  & 12:49:53.62 & $-$41:16:27.3  &  $3918\pm36$       &   8.89  &  {\small $H_\beta$,$Mg$} \\
 15    &  GC-B  & 12:49:54.72 & $-$41:16:41.1  &  $3890\pm38$       &   3.69  &  {\small $Mg$,$NaD$,$H_\alpha$} \\
 16    &  GC-B  & 12:49:56.26 & $-$41:16:34.8  &  $3617\pm27$       &   4.76   &  {\small $H_\beta$,$H_\alpha$} \\
 17    &  GC-B  & 12:49:55.49 & $-$41:16:37.7  &  $ 3750\pm54$      &   9.01   &  {\small $H_\beta$,$NaD$} \\
 18    &  GC-B  & 12:49:52.14 & $-$41:17:10.7  &  $3808\pm24$       &  4.09   &  {\small $H_\beta$,$NaD$} \\ 
 \vspace{0.2cm}
 19    &  GC-B  & 12:49:53.81 & $-$41:17:14.7  &  $3599\pm46$       &  8.89  &   {\small $H_\beta$,$Mg$} \\

 20    &  GC-C  & 12:49:56.26 & $-$41:16:34.8  &  $ 3778\pm45$      &  6.77  &   {\small $NaD$}  \\
 21    &  GC-C  & 12:49:53.18 & $-$41:16:29.2  &  $3793\pm67$       &  5.78  &   {\small $Fe5270$,$NaD$}  \\
 22    &  GC-C  & 12:49:55.36 & $-$41:16:41.8  &  $ 3833\pm110$     &  3.14  &   {\small $H_\alpha$}  \\
 23    &  GC-C  & 12:49:52.71 & $-$41:16:54.9  &  $ 3744\pm32$      &  5.1   &   {\small $H_\beta$}  \\
 24    &  GC-C  & 12:49:53.82 & $-$41:16:40.2  &  $ 3705\pm37$      &  2.86  &   {\small $NaD$,$H_\alpha$}  \\
 25    &  GC-C  & 12:49:54.03 & $-$41:16:56.6  &  $ 3916\pm37$      &  2.2  &   {\small $H_\beta$,$Mg$,$Fe5270$,$NaD$,$H_\alpha$}  \\
 26    &  GC-C  & 12:49:52.54 & $-$41:17:02.1  &  $3839\pm41$       &  2.35  &   {\small $H_\beta$,$H_\alpha$} \\
 27    &  GC-C  & 12:49:52.74 & $-$41:16:51.9  &  $4008\pm23$       &  5.06  &   {\small $H_\beta$,$Mg$} \\
 28    &  GC-C  & 12:49:56.53 & $-$41:16:53.8  &  $3902\pm48$       &  3.44  &   {\small $H_\beta$}  \\

\midrule

 29    & STAR   & 12:49:52.79  & $-$41:16:37.6 & $-170\pm14$        & 19.07 &  $p=0.2706$, $PM=4.480$ \\
 30    & STAR   & 12:49:56.25  & $-$41:16:40.1 & $1\pm9$            & 9.09 &  $p=0.4356$, $PM=14.768$ \\
 31    & STAR   & 12:49:55.32  & $-$41:16:52.0 & $-164\pm8$         & 5.81 &  $p=0.0963$, $PM=8.068$ \\
 32    & STAR   & 12:49:53.89  & $-$41:16:27.2 & $-93\pm10$         & 5.27 &  $p=1.1070$, $PM=7.016$ \\
 33    & STAR   & 12:49:54.79  & $-$41:16:48.3 & $359\pm16$         & 22.56 &  $p=0.2365$, $PM=11.933$ \\
 34    & STAR   & 12:49:54.56  & $-$41:16:49.2 & $120\pm13$         & 13.73 &  $p=0.2013$, $PM=3.914$ \\
 35    & STAR   & 12:49:53.82  & $-$41:16:18.1 & $-274\pm42$        & 10.63 &  no Gaia Data \\
 36    & STAR   & 12:49:55.86  & $-$41:17:14.2 & -                  & -    &  $p=0.6112$, $PM=9.133$ \\

\midrule

37    &  G  &    12:49:51.95   & $-$41:17:02.4 &  $5328\pm56$       & 4.23 &   {\small Likely Bkg-G;  $H_\beta$}   \\
38    &  G  &    12:49:52.40   & $-$41:16:27.6 &  $4465\pm59$       & 7.35  &   {\small Likely Bkg-G; $H_\beta$}   \\
39    &  G  &    12:49:56.55   & $-$41:16:31.1 &  $4661\pm42$       & 2.02  &   {\small Likely Bkg-G; $H_\beta$}   \\
40    &  G  &    12:49:52.91   & $-$41:16:21.6 &  $4976\pm82$       & 3.60  &   {\small Likely Bkg-G; $H_\beta$}   \\
41    &  G  &    12:49:54.31   & $-$41:17:14.3 &  $3684\pm49$       & 4.70    &   {\small Likely Bkg-G; $H_\beta$,Mg,NaD}   \\
42    &  G  &    12:49:52.37   & $-$41:17:14.1 &  $4058\pm75$       & 3.80   &   {\small Likely Bkg-G; $H_\beta$}   \\

\bottomrule
\end{tabular}
\end{table*}

\end{appendix}

\end{document}